\documentclass{aa}

\usepackage{graphicx}
\usepackage{amsmath,amssymb}    
\usepackage{multirow}
\usepackage[varg]{txfonts}
\usepackage{natbib,twoopt}
\usepackage{rotating}
\usepackage{upgreek}
\usepackage[colorlinks=true, allcolors=blue]{hyperref}
\usepackage{orcidlink}
\let\orcid\orcidlink

\bibpunct{(}{)}{;}{a}{}{,}

\makeatletter
\renewcommand*\aa@pageof{, page \thepage{} of \pageref*{LastPage}}
\makeatother

\definecolor{grey}{rgb}{0.4,0.5,0.6}
\definecolor{brown}{rgb}{0.65,0.16,0.16}
\definecolor{darkgreen}{rgb}{0.0,0.45,0.0}
\definecolor{darkorange}{rgb}{0.9,0.2,0.0}

\defcitealias{tremaine+77}{TR}
\defcitealias{DiazGimenez+20}{Paper~I}
\defcitealias{DiazGimenez+21}{Paper~II}
\defcitealias{Taverna+22}{Paper~III}
\defcitealias{Taverna+22r}{III}
\defcitealias{zandivarez+23}{Paper~IV}
\defcitealias{taverna+24}{Paper~V}

\begin{document}

   \title{Compact groups of galaxies in DESI DR1}


   \author{Ailen R. Callen\orcid{0009-0006-6007-3115}\inst{1,2}
        \fnmsep\thanks{\email{ailen.callen@mi.unc.edu.ar}}
          \and
          Eugenia Díaz-Giménez\orcid{0000-0001-5374-4810}\inst{1,2}
          \and
          Ariel Zandivarez\orcid{0000-0003-1022-1547}\inst{1,2}
          }

   \institute{Universidad Nacional de C\'ordoba (UNC). Observatorio Astron\'omico de C\'ordoba (OAC). C\'ordoba, Argentina
         \and
             CONICET. Instituto de Astronom\'ia Te\'orica y Experimental (IATE). Laprida 854, X5000BGR, C\'ordoba, Argentina
             }

   \date{Received XXX XX 2026 / Accepted XXX XX 2026}

 
  \abstract
   {Compact groups (CGs) of galaxies are among the densest galaxy environments in the Universe and are ideal for studying galaxy interactions and evolution, but most available CG catalogues are limited to the local Universe.
   }
   {We present the first set of CG catalogues identified from the first public data release of the Dark Energy Spectroscopic Instrument survey (DESI).
   Our aim is to construct large spectroscopic samples of CGs at intermediate redshifts and investigate their dynamical and photometric properties, member-galaxy populations, and evolution with redshift.
   }
   {Using the DESI Bright Galaxy Survey, we identified CGs following Hickson-like criteria. Four main catalogues were constructed by varying the magnitude-gap parameter, yielding samples of 3\,600--22\,000 systems reaching redshifts up to 0.5. We analysed the dynamical and photometric properties of the groups and their member galaxies and explored their redshift dependence. 
   }
   {The different magnitude-gap selections produce CG samples with broadly similar properties, although larger magnitude gaps are associated with slightly brighter galaxies and smaller projected separations. 
   The fractions of red, old, quenched and early-type member galaxies increase with stellar mass and are 10--15\% higher than those of control samples at intermediate masses mainly for CGs identified with the largest magnitude gap. 
   These fractions also increase with group velocity dispersion, whereas their trends with crossing time are weaker and depend on the sample.
   In volume-limited samples, the space density of CGs shows no significant evolution with redshift within the uncertainties, and neither do most CG properties. Only the fractions of evolved galaxies show evolution with redshift.
    }
   {We present the largest spectroscopic catalogues of Hickson-like CGs currently available at intermediate redshifts. 
   The weak evolution of their abundance and overall properties provides new constraints on galaxy evolution in dense environments and a valuable reference for future studies.}

                
   \titlerunning{Compact groups of galaxies in DESI DR1}
   \authorrunning{A.R. Callen, E. D\'iaz-Gim\'enez \& A. Zandivarez }
   \maketitle
%

\section{Introduction}
Compact groups (CGs) of galaxies are small systems, typically composed of three to a few galaxies, characterised by high projected densities and small intergalactic separations comparable to the sizes of their member galaxies. Despite containing only a few members, they are very dense galaxy systems where their short crossing times suggest that galaxy interactions and mergers should play a major role in their evolution \citep{Mamon86,Verdes-Montenegro+01}. As a consequence, CGs represent extreme environments and constitute ideal laboratories for studying galaxy formation and evolution (e.g. \citealt{hickson+97,Johnson+07,Walker+13}).

Motivated by the interest in these systems, several early studies searched for CGs, leading to the construction of the well-known catalogue developed by \cite{Hickson82}, who identified 100 CGs through visual inspection of the Palomar Sky Survey prints. The selection was based on three main criteria: population (four or more bright galaxies), compactness (high mean surface brightness), and isolation (without nearby galaxy companions). Later, \cite{Hickson92} incorporated spectroscopic information and introduced a velocity concordance criterion, establishing what are now commonly known as Hickson's criteria.

Since the original work of \cite{Hickson82}, numerous CG catalogues have been constructed using Hickson-like algorithms (e.g. \citealt{Prandoni+94,Iovino+02,Lee+04,decarvalho+05,pompei+12,DiazGimenez+12, sohn+15,DiazGimenez+18,zheng+20, soto+22,zandivarez+22}).

Low-redshift CG samples show a consistent observational picture in several respects, although some discrepancies remain unresolved. There is broad agreement that their densities are comparable to those in the central regions of rich clusters, but have low velocity dispersions.  Their resulting short crossing times give rise to some questions: early simulations predicted very rapid mergers of group members \citep{barnes+89,Mamon87}, in tension with the observed abundance of CGs. This discrepancy motivates different explanations, from extended dark matter haloes that could stabilise the groups \citep{Athanassoula+97}, or that many CGs are chance alignments or structures embedded in larger systems \citep{Mamon86,Taverna+22}. Regarding their galaxy populations, there is broad agreement on the high fractions of early-type galaxies (E/S0) and signs of tidal interactions \citep{MendesdeOliveira&Hickson94,mendes+03}, as well as the systematic HI deficiency of spiral galaxies relative to field galaxies \citep{Verdes-Montenegro+01,jones+23}. About the effects on star formation, some studies reported systematic suppression due to interaction-driven shocks \citep{cluver+13,alatalo+14}, whereas others found enhanced star formation in early-type galaxies associated with recent gas accretion \citep{bitsakis+11}. There is also no consensus on whether the structural and kinematic properties of CG galaxies differ from those of field galaxies. Some studies found no significant differences \citep{mendes+03}, while others reported unusual rotation curves in a substantial fraction of spiral galaxies \citep{rubin+91} and truncated stellar populations in elliptical galaxies \citep{delarosa+07}. Finally, considerable evidence indicates that a substantial fraction of CGs are embedded in larger-scale structures, raising questions about the effectiveness of Hickson's isolation criterion \citep{DiazGimenez+15,Taverna+22,taverna+23}.

However, these studies are restricted to the local Universe, with CG samples located, on average, at $z\leq 0.1$. On the other hand, only a few works have explored CGs at intermediate redshift (e.g. \citealt{Lee+04,decarvalho+05,pompei+12,McConnachie+09}) or beyond, generally focusing on individual systems rather than statistically significant catalogues (e.g. \citealt{gutierrez+11,shih+15,nielsen+22,gordon+23,wei+26}). 
More recently, \cite{zandivarez+24} presented the first statistically significant CG catalogue at intermediate redshift. Using the GAMA spectroscopic survey \citep{gama,gama2}, the authors applied Hickson-like criteria varying the allowed magnitude range among group members and the velocity limit. This produced five samples of different depths, containing approximately 400 to 2400 systems and reaching redshifts of $z\sim0.4$. The general properties of these CGs are consistent across the samples and with previous studies. CGs show a higher fraction of quenched galaxies than loose groups. Approximately 45\% of the CGs are embedded in larger structures. These embedded CGs are more compact and have higher velocity dispersions, shorter crossing times, higher fractions of quenched galaxies, and brighter first-ranked galaxies than their non-embedded counterparts. Overall, the authors find no significant evolution in CG properties with redshift.
However, the GAMA survey in the three equatorial regions is limited to a small area of the sky, covering only $\sim$ 180 deg$^2$. This restricted angular coverage may introduce biases associated with cosmic variance. In addition, although this catalogue represented the first statistical CG sample at intermediate redshift, its relatively small number of systems limits detailed statistical analyses in some cases.

The first public data release of the Dark Energy Spectroscopic Instrument survey (DESI DR1, \citealt{desi}) provides an opportunity to overcome these limitations. DESI DR1 with high redshift completeness covers an area approximately 20 times larger than GAMA, enabling the identification of CGs over a much wider region of the sky. This not only allows the construction of substantially larger samples, improving the statistical significance of the analysis, but also reduces potential biases associated with limited sky coverage.

In this context, the paper is organised as follows. In Sect.~\ref{sec:samples} we present the parent galaxy catalogue, while in Sect.~\ref{sec:CGs} we describe the identification of CGs in the parent survey. In Sect.~\ref{sec:props} we analyse several CG properties, compare them with those of CG catalogues available in the literature, and examine their evolution with redshift.
Finally, we summarise and discuss our main results in Sect.~\ref{sec:concl}.

\begin{table}
\caption{Selection of the DESI DR1 parent galaxy sample.}
\label{tab:cutflow}
\parindent=0pt
\tabcolsep=1.5pt
\begin{tabular}{lll}
\hline\hline
Step & Criterion & $N_{\rm gal}$ \\
\hline
\multicolumn{3}{l}{\it Inherited from the DR1 LSS catalogue)} \\
\multicolumn{3}{l}{\rm(\citealt{ross+25lss}; \citealt{adame+25lss})} \\
-- & BGS BRIGHT target selection ($z \le 0.5$) &   \\
-- & Imaging, bright-star and hardware vetoes &  \\
-- & Fibre assignment (mock test in Sect.~\ref{apx:0fib}) &   \\
-- & Spectroscopic success (ZWARN$=0$, $\Delta\chi^2>40$) &  \\
1 & Retrieved BGS sample & 3\,957\,865  \\
\hline
\multicolumn{3}{l}{\it Applied in this work} \\
2 & $r \le 19.5$ & 3\,909\,208  \\
3 & Survey completeness $\ge 90\%$ & 1\,746\,487  \\
4 & Observed $g-r \le 3$ & 1\,746\,479 \\
\hline
\multicolumn{3}{l}{\it Subsamples used in {\rm Sect.~\ref{sec:galpop}}} \\
5 & Valid stellar mass and sSFR \citep{zou+24} & 1\,731\,880 \\
6 & Valid stellar mass, sSFR, $n_s$ and $D_n4000$ & 1\,728\,974 \\
\hline
\end{tabular}
\tablefoot{The first section of the table correspond to selection effects inherited from the LSS catalogue, which are not counted separately because the catalogue is distributed after these criteria are applied. The number of galaxies is given after each criterion is applied sequentially. The CG identification criteria and the removal of systems near the mask edges are summarised in Table~\ref{tab:1} and Sect.~\ref{sec:CGs}.}
\end{table}

\section{DESI DR1: The parent galaxy catalogue}
\label{sec:samples}

\begin{figure}[t]
    \centering
    \includegraphics[trim={0 4cm 0 0},clip,width=0.9\linewidth]{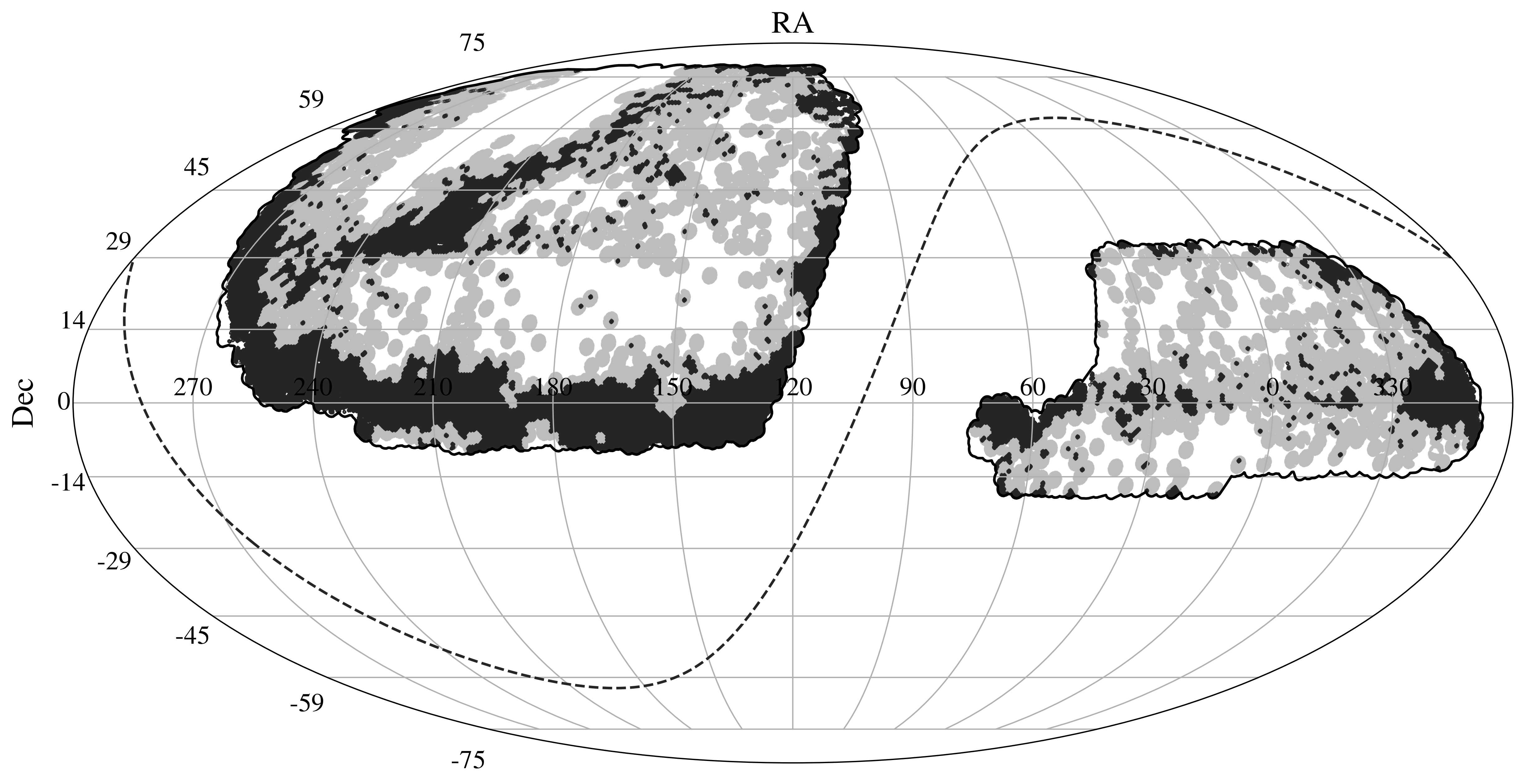}
    \includegraphics[trim={0 4cm 0 0},clip,width=0.9\linewidth]{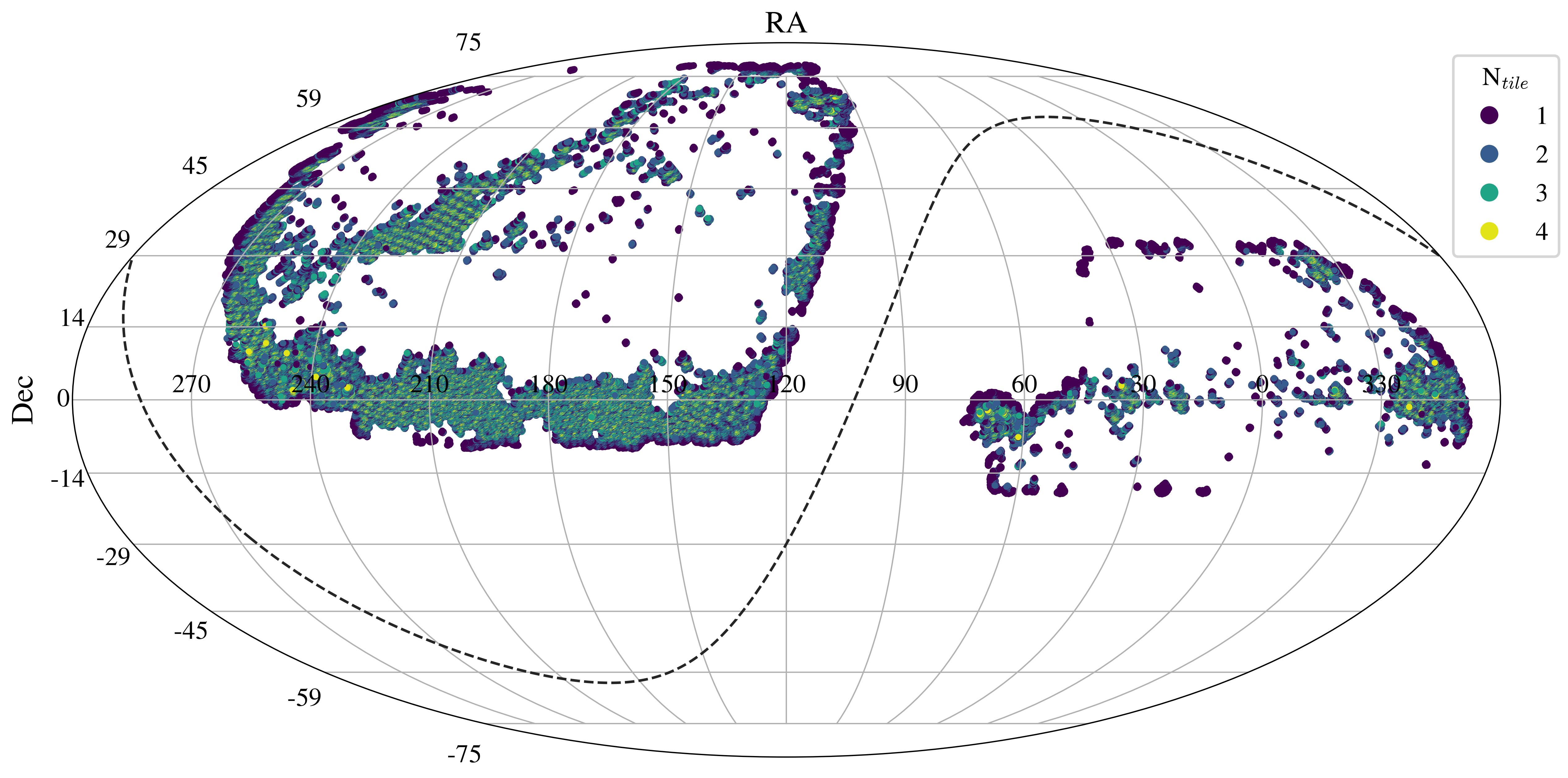}
    \includegraphics[trim={0 4cm 0 0},clip,width=0.9\linewidth]{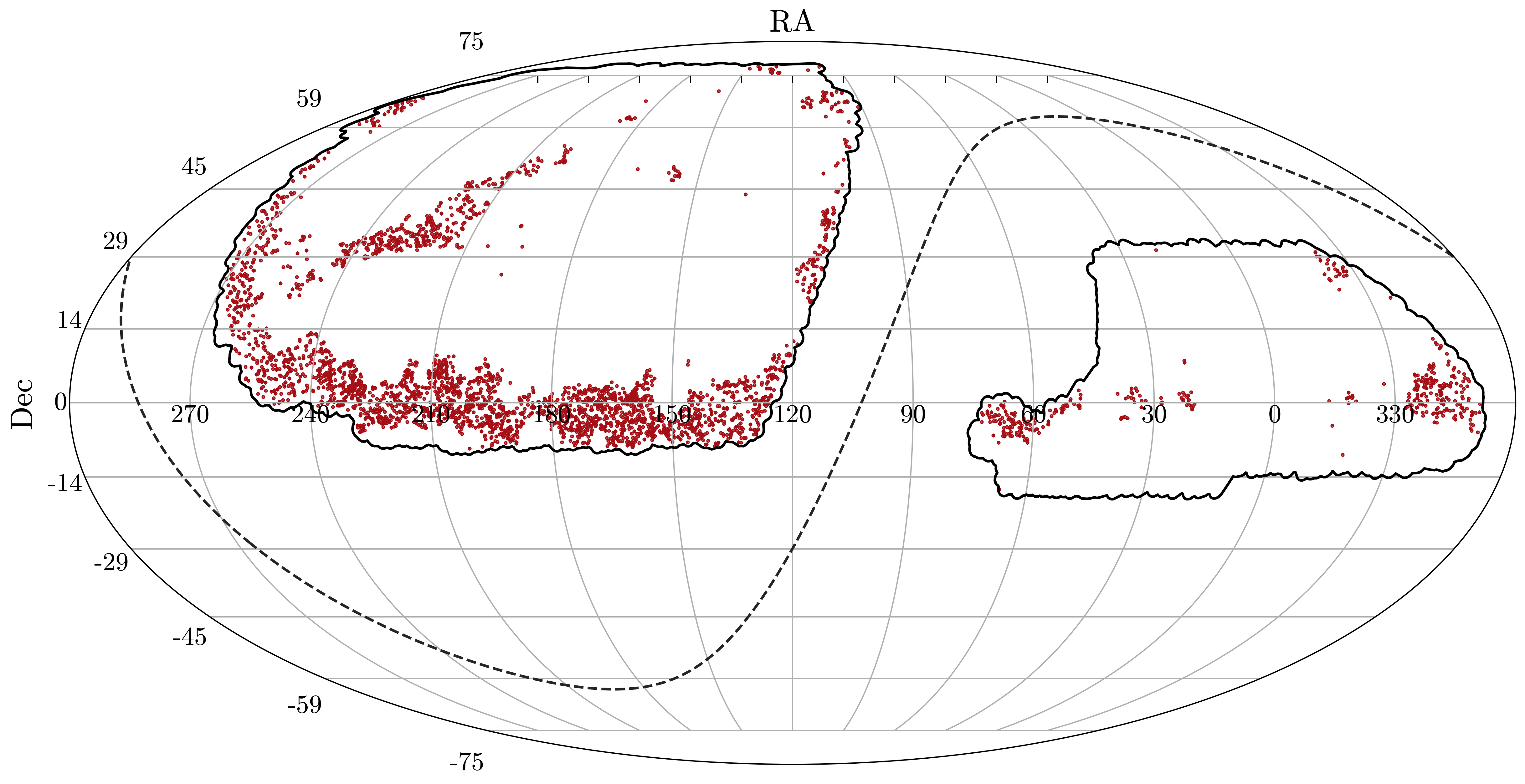}
    \caption{Equal-area Mollweide projections in equatorial coordinates. The outer contour (black solid line) indicates the DESI main-survey footprint, while the dashed line shows the Galactic plane. The top map shows the DESI DR1 galaxy sample (grey points) and the subsample obtained after applying the completeness mask ($>90\%$; black points). The middle map shows the $N_{tile}$ values for the galaxies used in this work. The bottom map shows the centres of the CGs identified in the $\Delta m3$ sample (see Sect.~\ref{sec:CGs}).}
    \label{fig:1}   
\end{figure}

The main galaxy survey adopted in this work is the ongoing Dark Energy Spectroscopic Instrument survey (DESI), a wide-field multi-object spectroscopic survey designed to map the large-scale structure of the Universe over roughly 14\,000 deg$^2$ of the sky \citep{desi+16,desi+22}. 
We base our analysis on the first public data release (DR1), which became available in March 2025 \citep{desi}. This release includes observations obtained during the first year of the main survey (May 2021--June 2022) for more than 18 million targets. 
In this work, we used one of the DESI DR1 Large-Scale Structure catalogues described by \cite{ross+25lss} and \cite{adame+25lss}. Specifically, we selected the Bright Galaxy Survey (BGS) sample \citep{desiBGS} from the bright-time programme of the main survey and downloaded it from CosmoHub \citep{carretero+17,TALLADA+20}\footnote{\url{https://cosmohub.pic.es/}}.
The BGS is a flux-limited sample with an apparent-magnitude limit of $r_{\rm lim}=19.5$ in the Sloan Digital Sky Survey (SDSS) $r$ band and galaxy redshifts $z \leq 0.5$. The catalogue includes only sources with high-quality spectroscopic fits, selected by requiring \texttt{ZWARN = 0} and \texttt{DELTACHI2 > 40}, providing successful spectroscopic classifications for $\sim 99\%$ the BGS galaxies. The retrieved sample comprises 3\,957\,865 galaxies.
Additionally, we excluded very nearby galaxies ($z < 0.01$) and objects with observed colours $g-r > 3$ to avoid stellar contamination. We also used the main-survey completeness map for the bright survey to select only galaxies located in regions with at least 90\% completeness. This produces a galaxy sample with a very high completeness level (mean completeness of $\sim 99\%$).   
The final sample comprises 1\,746\,479 galaxies over a solid angle of 3285 deg$^2$ (see Table~\ref{tab:cutflow}). The top panel of Fig.~\ref{fig:1} shows an equal-area Mollweide projection in equatorial coordinates of all galaxies in the original BGS catalogue (grey points) and those located within regions where the survey completeness is $\ge 90\%$ (black points).

It is important to note that selecting a region with nearly 100\% completeness using this mask does not imply that almost all photometric targets in that region were observed. Instead, it indicates that the region was fully covered according to the DESI tiling strategy. The fraction of individual photometric targets with spectroscopic observations remains below 100\% because of physical and instrumental limitations, fibre collisions, target-priority rules, redshift failures, and systematic effects in the imaging and photometry \citep{desi}.
For the BGS bright-time sample used here, fibre collisions are the most relevant source of incompleteness. They occur because two targets separated by less than a given angular distance cannot be observed simultaneously. Previous studies find fibre-assignment rates for individual targets over the full DR1 footprint of 62--64\% for BGS galaxies with $r$-band absolute magnitudes brighter than $-21.5$ \citep{lasker+25,adame+25lss}. Additional spectroscopic passes can partly reduce this incompleteness. The number of overlapping tiles covering each galaxy in our sample, denoted by $N_{tile}$, is shown in the middle panel of Fig.~\ref{fig:1}. \cite{adame+25lss} find that the fibre-assignment rate for the BGS can reach 90\% when only regions with $N_{tile}\ge 3$ are considered.
However, imposing a lower limit on $N_{tile}$ would substantially reduce the parent galaxy sample and produce heterogeneous angular coverage. We therefore did not apply such a cut. 
Instead, we used mock catalogues to assess how the loss of close galaxy pairs due to fibre collisions affects the identification of CGs (Sect.~\ref{sec:CGs} and Appendix~\ref{apx:0fib}). Other selection effects inherited from the LSS catalogue, such as imaging vetoes and redshift failures, were not modelled, as they are subdominant in the high-completeness regions considered here.

To estimate the galaxy rest-frame absolute magnitudes $M$, we computed k-corrections $K$, using the code developed by \cite{Chilingarian+12}, that used the \cite{hogg+02} convention of $M=m-5\log(d_L/10 \, {\rm pc})-K$, where $d_L$ is the luminosity distance.
We adopted the cosmological parameters from \cite{Planck+14}: $\Omega_m = 0.315$ (matter density parameter), $h = 0.673$ (dimensionless Hubble constant at $z = 0$), and $\sigma_8 = 0.8344$ (standard deviation of the power spectrum on a scale of 8 $h^{-1}$ Mpc). 

Finally, we used the stellar masses and specific star formation rates (sSFRs) estimated by \cite{zou+24} through stellar population synthesis fitting of multiwavelength photometric data with the CIGALE code \citep{CIGALE}. This code reconstructs spectral energy distributions using the simple stellar population models of \cite{ssp_bc03}, the initial mass function (IMF) of \cite{chabrier+03}, and a delayed star formation history\footnote{Available at \url{https://data.desi.lbl.gov/doc/releases/dr1/vac/stellar-mass-emline/.}}.
It is worth noting that previous studies have argued that this IMF may not properly reproduce the low-mass end of the stellar population and does not account for possible variations of the IMF with the star-forming environment (e.g. \citealt{kroupa+03,kroupa+13,zonoozi+19,haslbauer+24}). Therefore, some of the results presented in this work that depend on these parameters might change if an alternative or environment-dependent IMF were adopted.

\begin{figure}
    \centering
    \includegraphics[width=0.8\linewidth]{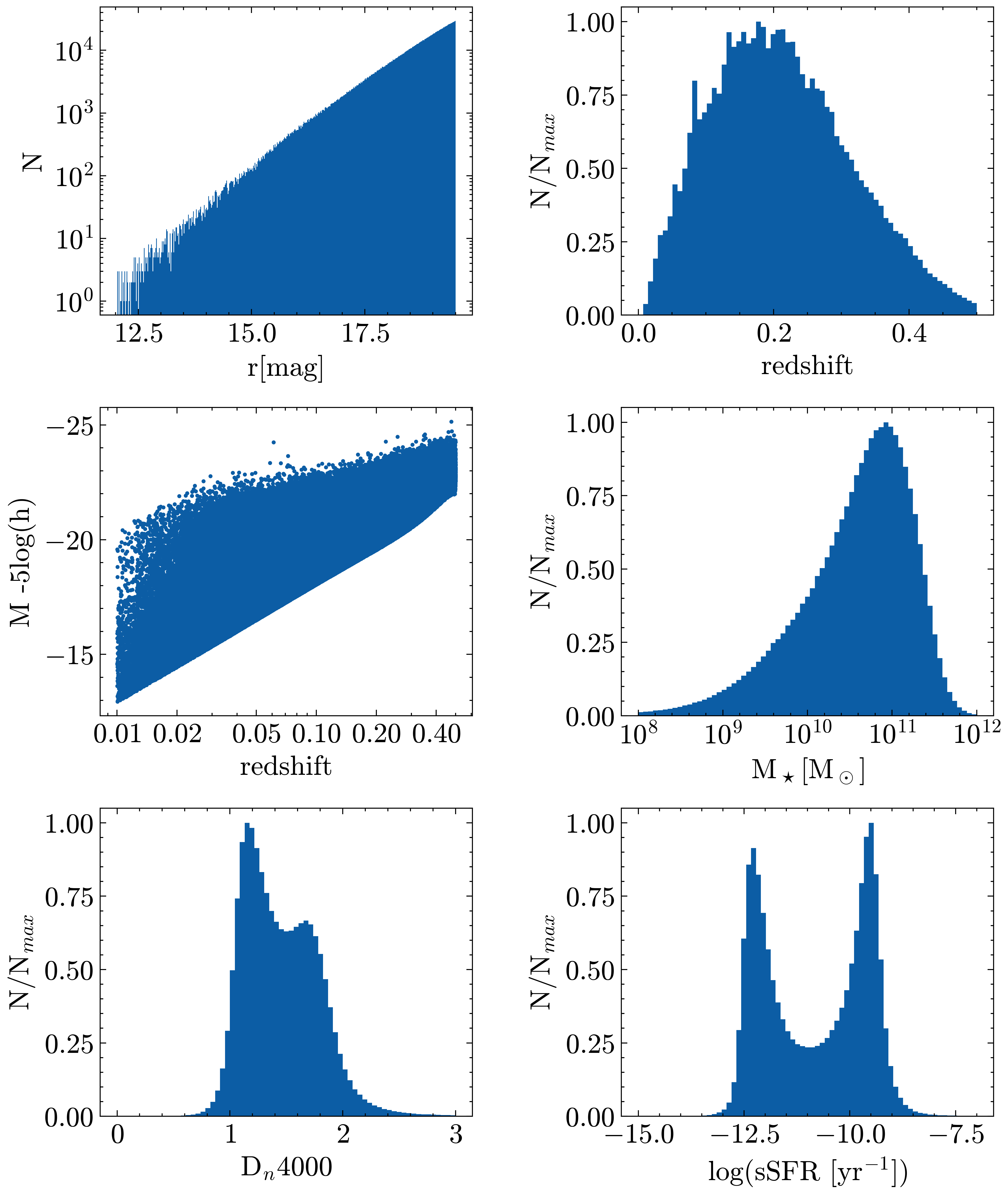}
    \includegraphics[width=0.8\linewidth]{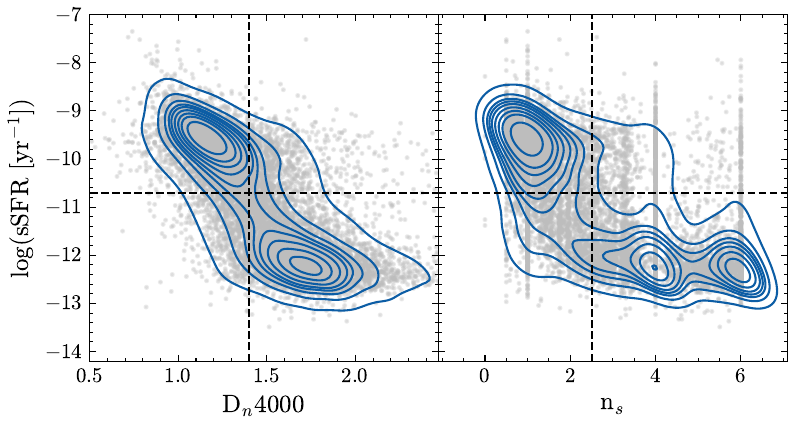}
    \caption{Distribution of properties for DESI DR1 galaxies in the main galaxy sample: apparent magnitude and redshift (first row), absolute magnitude in the $r$ band as a function of redshift and galaxy stellar mass (second row), D$_n$4000 index and specific star formation rate (third row), 
    specific star formation rate as a function of the D$_n$4000 and Sersic indices (fourth row). Grey points in the bottom panels represent the full galaxy sample, and blue contours show the isodensity levels. Horizontal and vertical dashed lines indicate the thresholds used to separate the two galaxy populations associated with each property.}
    \label{fig:2}   
\end{figure}

Some properties of the final DESI DR1 galaxy sample are shown in Fig.~\ref{fig:2}. This figure displays the apparent magnitude distribution in the $r$-band up to the survey limit of 19.5, together with the redshift distribution of the galaxy sample, which reaches a maximum redshift of 0.5 and has a median value of 0.19. We also show the $r$-band absolute magnitude as a function of redshift and the stellar mass distribution, which has a median value of $4.68\times10^{10}$ M$_{\odot}$. Finally, we show the distributions of two parameters commonly used to distinguish between galaxy populations: the D$_n$4000 index and the specific star formation rate (sSFR). The D$_n$4000 index is an indicator of galaxy age and is defined as the ratio of the average flux in the 3850--3950 and 4000--4100\,\AA{} bands \citep{Balogh+99}. Both distributions are mainly bimodal, but the separation between the two galaxy populations is clearer when sSFR is used. 

\begin{figure}
    \centering
    \includegraphics[width=0.8\linewidth]{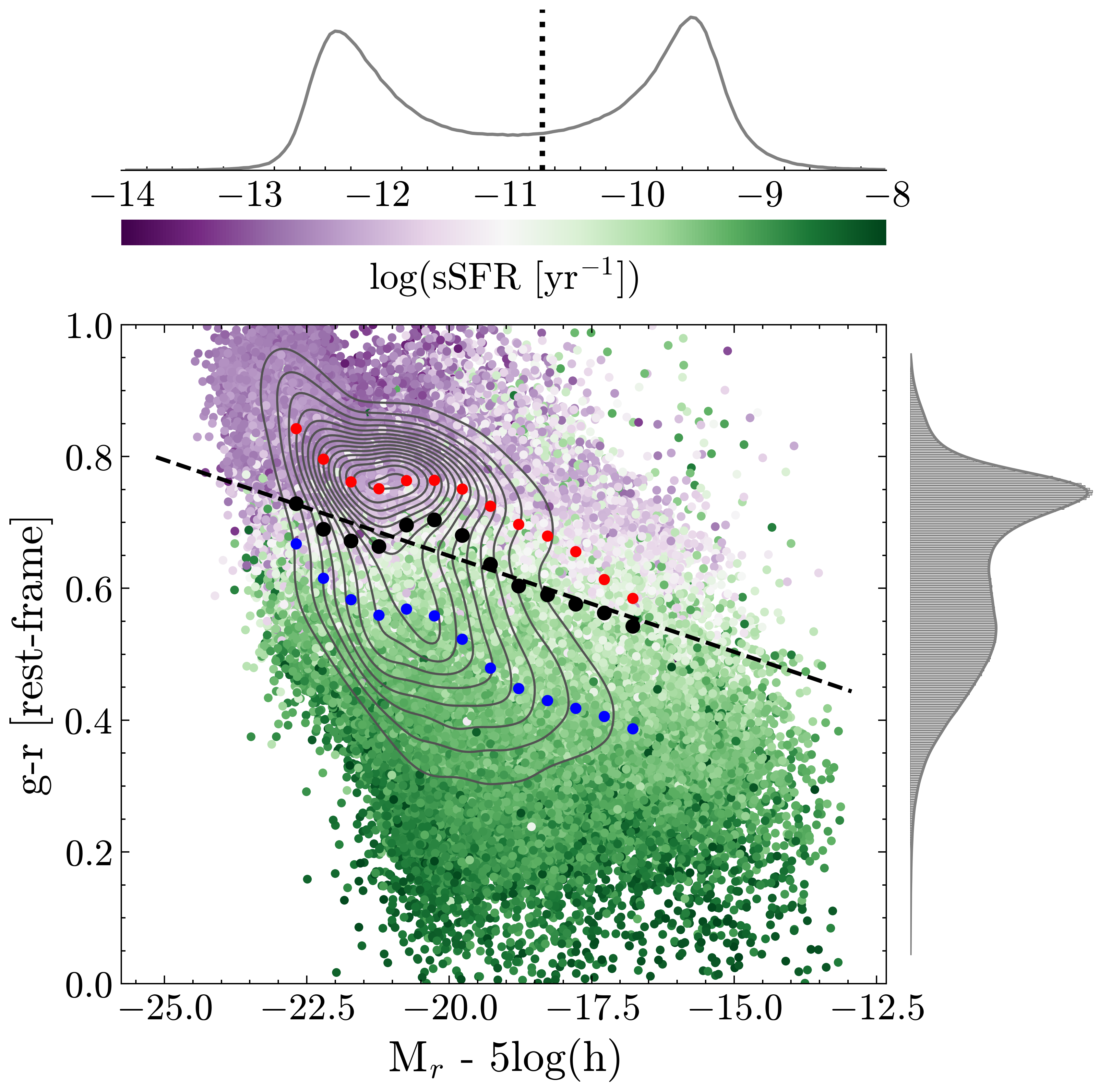}
    \caption{Colour--magnitude diagram for DESI DR1 galaxies, colour-coded by the logarithm of the specific star formation rate (sSFR). Red and blue points mark the centroids of the Gaussian components fitted to the two galaxy populations in bins of absolute magnitude. Black points mark the intersections of the two Gaussian components; the dashed black line shows a linear fit to these points, used to separate red and blue galaxies. The marginal panels show the colour distribution (right) and the sSFR distribution (upper). The vertical dotted line in the upper panel marks the threshold of $\log(\mathrm{sSFR/yr}^{-1})=-10.7$ used to distinguish quenched galaxies (to the left) from star-forming galaxies (to the right).}
    \label{fig:3}   
\end{figure}

Throughout this work, we classify galaxies into different populations. First, we consider the distribution of the D$_n$4000 index. Following \cite{Kauffmann+03}, we adopt a threshold of D$_n$4000 = 1.4 to separate galaxies dominated by old stellar populations (D$_n$4000 $>$ 1.4) from those with more recent star formation (D$_n$4000 $\leq$ 1.4). 
Another classification can be obtained using the sSFR. Several thresholds have been proposed in the literature (e.g. \citealt{henriques+17, Cora+18, Ayromlou21}); in this work, we adopt a value of $\log(\mathrm{sSFR/yr}^{-1}) = -10.7$, following \cite{zandivarez+24}, to distinguish between star-forming and quenched galaxies.
In the bottom left panel of Fig.~\ref{fig:2}, we show the relation between sSFR and the D$_n$4000 index, where two well-defined populations are observed. Galaxies with high D$_n$4000 values have low sSFRs, indicating quenched galaxies dominated by older stellar populations. Conversely, galaxies with low D$_n$4000 values and high sSFRs are actively star-forming and dominated by younger stellar populations. This behaviour reflects the well-known correlation between stellar populations age and star formation activity. Alternatively, we can also use the Sérsic index $n_s$ to describe the radial concentration of the projected light distribution of a galaxy \citep{sersic63}. The intensity at a given radius $r$ is given by
$I(r)=I_e \exp\left[-b_n\left(\left(\frac{r}{r_e}\right)^{\frac{1}{n_s}}-1\right)\right]$,
where $I_e$ is the intensity at the effective radius $r_e$ (containing half of the total light), and $n_s$ is the Sérsic index which controls the degree of curvature of the profile. Values of $n_s$ equal to 1 and 4 are equivalent to an exponential and de Vaucouleurs profile, respectively.
The value of $n_s$  provided in the pipeline of DESI DR1 is the index of the best model fit  measured jointly using all optical bands. Previous works have proven that $n_s > 2.5$ is a suitable cutoff to select early type galaxies validated with morphologically classified galaxies \citep{ross+25,saulder+23,moustakas+23,kim26}. From the bottom right panel of Fig.~\ref{fig:2} we also observe a clear distinction between two galaxy populations, since most of the low star-forming galaxies can be considered also early-type galaxies.

Galaxies can also be classified according to their optical colours: red galaxies are usually associated with older, quenched populations, whereas blue galaxies are typically linked to younger, star-forming ones. In this work, we use the rest-frame colour $g-r$ to differentiate between red and blue galaxies, following a procedure similar to that used in previous works (e.g., \citealt{zm+11,taverna+23,zandivarez+24}).
We divided the sample into bins of absolute magnitude in the $r$ band and fitted two Gaussian functions to the $g-r$ colour distribution of galaxies within each bin. The intersection of these Gaussian functions in each bin defines the colour threshold. We then used these thresholds to fit a linear function. The best fit is $p(x) = - 0.02912\,x + 0.0668$, with $x=M_r - 5\log(h)$. Figure~\ref{fig:3} shows the colour-magnitude diagram for all galaxies in DESI DR1; the dashed line represents the linear function $p(x)$ used to distinguish between red and blue galaxy populations.
This figure also shows that the association between red galaxies and galaxies with very low star formation is not straightforward, particularly for low-luminosity galaxies, since some red galaxies still have high star formation rates.

\section{Compact groups in DESI DR1}
\label{sec:CGs}

The identification of CGs is performed using a Hickson-like finding algorithm that searches for galaxy systems satisfying constraints on membership, compactness, relative isolation, velocity concordance, and the flux limit of the brightest group galaxy (BGG) \citep{zandivarez+22}.
The identification criteria are as follows: 
\begin{itemize}
    \item Population: there are between three and ten members (including the brightest) within a $\Delta m$-magnitude range from the brightest.
    \item Flux limit of the BGG: the BGG of the system must be at least $\Delta m$ magnitudes brighter than the catalogue magnitude limit ($r_{\rm lim}=19.5$).
    \item Velocity concordance: galaxy members are within $V_{lim}$ from the median velocity of the system \citep{Hickson92}. Following \cite{zandivarez+24}, we select $V_{lim}=500 \rm \, km\,s^{-1}$.
    \item Compactness: the group surface brightness is less than or equal to $26.33 \, \rm mag \, arcsec^{-2}$ in the $r$-band\footnote{This value is an adaptation of the $26 \, \rm mag \, arcsec^{-2}$ originally selected by \cite{Hickson82} in the R band \citep{DiazGimenez&Mamon10}}. 
    \item Relative or local isolation: there are no other bright galaxies (within a $\Delta m$-magnitude range from the brightest galaxy, or brighter) within three times the angular radius of the smallest circle that encloses all galaxy members.
\end{itemize}

Following the procedure in \cite{zandivarez+24}, we explore different values of $\Delta m$. The original criterion is defined with $\Delta m = 3$, although several authors have adopted alternative values in different studies (e.g. \citealt{Barton96,Iovino+03, decarvalho+05, zheng+20}). Changing the value of $\Delta m$ has a direct impact on other criteria. For example, it affects the isolation criterion, since it determines which galaxies are considered potential interlopers within the isolation region. It also affects the flux-limit condition, since constructing a complete and homogeneous sample in redshift requires selecting groups whose brightest galaxy satisfies $m_{\rm bright} \le m_{\rm lim} - \Delta m$.  
Varying $\Delta m$ allows us to obtain CG samples with different redshift distributions, increasing the depth of the catalogue as $\Delta m$ decreases. We used $\Delta m=3$, 2 and 1.
We also include a sample without imposing any $\Delta m$ constraint ($\Delta m 0$). Although this sample is inhomogeneous in redshift, it is comparable to previous catalogues available in the literature (e.g. \citealt{zheng+20}). 

\begin{table}
    \centering
    \caption{Identification criteria and CG sample sizes.}
    \label{tab:1}
    \parindent=0pt
    \tabcolsep=0.5pt
    \begin{tabular}{lcccccc}
        \hline\hline
        {\tiny Sample} & {\tiny Population} & {\tiny BGG flux} & {\tiny Compactness} & {\tiny Isolation} & {\tiny Velocity} &  \\
        \hline
        & {\tiny $N \geq 3$} & {\tiny $r_{\rm b} \leq r_{\rm blim}$} & {\tiny $\mu<26.33$} & {\tiny $\Theta_I>3\Theta_G$} & {\tiny $\Delta V<V_{\rm lim}$}& \\
         & {\tiny $N \in \Delta m$}  &  &  & {\tiny $N \in \Delta m$} &  & \\
        \hline
        & $\Delta m $ & $r_{\rm lim},  r_{\rm blim}$ & $\mu$  & $\Delta m$ &$V_{\rm lim}$ & $N_{\rm CG}$\\
        \hline
        {\tiny SDSS }         & 3  & 17.77;14.77  & obs  & 3   &      1000  & $\ \,1582$ \\
        {\tiny GAMA }         & 3  & 19.70;16.70 & obs   & 3   & $\ \,500$  & $\quad 438$ \\
        {\tiny $\Delta m3$-o} & 3  & 19.50;16.50 & obs   & 3   & $\ \,500$  & $\ \,2818$  \\
        {\tiny $\Delta m3$}   & 3  & 19.50;16.50 & rf   & 3   & $\ \,500$  & $\ \,3591$  \\
        {\tiny $\Delta m2$}   & 2  & 19.50;17.50 & rf   & 2   & $\ \,500$  & $\ \,6374$ \\
        {\tiny $\Delta m1$}   & 1  & 19.50;18.50 & rf   & 1   & $\ \,500$  & $\ \,5466$ \\
        {\tiny $\Delta m0$}   & None & 19.50;19.50 & rf & All & $\ \,500$  & 22779 \\
        \hline
    \end{tabular}
    \smallskip
    \parbox{0.95\linewidth}{\footnotesize
    \textbf{Notes:} $r_{\rm lim}$ is the catalogue magnitude limit, $r_{\rm blim} (=r_{\rm lim}-\Delta m)$ is the limiting magnitude of the brightest galaxy, $r_{\rm b}$ is the apparent magnitude of the brightest galaxy, $\mu$ is the group surface brightness measured in observer-frame (obs) or rest-frame (rf), $V_{\rm lim}$ is the maximum velocity difference, $\Theta_G$ is the radius of the smallest circle that enclosed all galaxy members, $\Theta_I$ is the isolation radius for the nearest non-member galaxy within $\Delta m$ and N$_{\rm CG}$ is the total number of CGs in each sample. SDSS refers to the CGs identified in \citep{zandivarez+22}, and GAMA to those identified in \citep{zandivarez+24}. Units: $\mu_{lim}$ is in mag arcsec$^{-2}$ and V$_{lim}$ is in km\,s$^{-1}$.}
\end{table}

In this work, we applied the compactness criterion using rest-frame surface brightness. Most previous studies used the observed surface brightness of the system, as originally proposed by Hickson, and required its value to remain below a fixed threshold. Since our samples extend beyond the local Universe, we considered the redshift dependence of surface brightness. \cite{tolman30} demonstrated that surface brightness decreases because of cosmological effects. In an expanding Universe, several effects must be taken into account: the decrease in photon energy, the reduction in the photon arrival rate, and the fact that objects were closer to the observer when their light was emitted, which changes the relation between physical area and apparent angular size. Together, these effects reduce surface brightness by a factor of $(1+z)^4$.
A redshift-dependent K-correction must also be included to estimate rest-frame surface brightness. For our sample, we therefore estimated the rest-frame surface brightness as
$$\mu_{\rm rf}=\mu_{\rm obs}-2.5\log((1+z_{CG})^4)-K$$
where
$$ \mu_{\rm obs}=-2.5\log\left(\frac{\sum_{i=1}^{N}F_i}{A}\right) \ , \ K=2.5\log\left(\frac{\sum_{i=1}^{N}F_i \ 10^{0.4K_i}}{\sum_{i=1}^{N}F_i}\right)$$
Here, $F_i=10^{-0.4 \, \displaystyle r_i}$, $r_i$~is the observer frame $r$-band magnitude of galaxy $i$, $A$ is the area in arcsec$^{-2}$ of the smallest circle that encloses the galaxy members, and $K_i$ is the galaxy K-correction.

In Appendix~\ref{apx:0}, we present a comparison based on DESI DR1 mock catalogues (Sect.~\ref{apx:0m}) to assess the effect of using $\mu_{\rm obs}$ or $\mu_{\rm rf}$ for CG identification (Sect.~\ref{apx:0mu}).
We note that this correction affects only the compactness criterion applied to the identified members, and does not account for galaxies missing from the parent catalogue because of the flux limit or the surface-brightness limit of the imaging, which could affect the population and isolation criteria.
We find that almost all systems identified using $\mu_{\rm obs}$ are also present in the sample identified using $\mu_{\rm rf}$. The latter sample is larger because the correction allows some systems whose observed surface-brightness values exceeded the threshold to now satisfy the compactness criterion. The completeness of the samples identified using $\mu_{\rm obs}$ relative to those identified using $\mu_{\rm rf}$ ranges from 70 to 90\%, depending on the adopted $\Delta m$, while the purity is always larger than $99\%$. We also compared the properties of the samples obtained with the two criteria. Although using $\mu_{\rm rf}$ yields a more complete sample, the properties of the two samples are in very good agreement (see Fig.~\ref{appfig:01} in Sect.~\ref{apx:0mu}).
We therefore applied the compactness criterion using the rest-frame surface brightness of each system when identifying CGs in DESI DR1. 
To perform comparisons with previous catalogues, we also identified a sample of CGs with $\Delta m=3$ using the observer-frame surface brightness ($\Delta m3$-o).

In addition, we exclude systems located close to the survey boundaries. To this end, using the HEALPix pixelisation scheme \citep{healpix}, we identify the pixels that fall within the isolation radius of the CG centre and calculate the percentage of these pixels that lie within the DESI DR1 mask. We only retain CGs for which 100\% of these pixels are within the mask. 
This selection affects only a small fraction of the identified systems, removing approximately 8\%, 7\%, 6\%, and 7\% of the $\Delta m3$, $\Delta m2$, $\Delta m1$, and $\Delta m0$ samples, respectively.

Table~\ref{tab:1} summarises the identification criteria adopted for each CG sample and the number of systems found in each case. For comparison, two previously published catalogues are also included in the table. We note that our samples are not identified with the original criteria of Hickson, but with Hickson-like criteria including several modifications adopted and tested in previous works \citep{Iovino+03, decarvalho+05, zheng+20, zandivarez+22, zandivarez+24}. 
We include triplets (increases the sample size), adopt a velocity filter of $500 \, {\rm km \, s^{-1}}$ (reduces the  interlopers); explore magnitude gaps smaller than the original $\Delta m=3$ (yields deeper samples of galaxies with more similar luminosities), and apply rest-frame surface brightness (recovers additional, slightly less compact systems at higher redshift). Comparisons with earlier catalogues should therefore take these differences into account.
Bottom panel of Fig.~\ref{fig:1} shows the spatial distribution of the $\Delta m3$ sample.
In Appendix~\ref{apx:1} we describe the details of the catalogue tables available online.

Regarding the number of systems in each sample, the $\Delta m0$ sample is the most numerous. However, it is not homogeneous, since no constraint is imposed on the flux of the brightest galaxy and, therefore, no magnitude-gap restriction is applied when searching for neighbours and potential interlopers. As a result, some potential members or interlopers may be missing from the parent catalogue. 
The remaining samples show a significant increase in the number of CGs compared to previous catalogues. In particular, when comparing the GAMA sample with the $\Delta m3$-o sample (both defined using similar selection criteria and comparable redshift ranges), we find an increase from 438 to 2818 systems (a factor of $\sim 6$), primarily due to the larger sky coverage of DESI DR1.

Finally, as discussed in Sect.~\ref{sec:samples}, the incompleteness of close galaxy pairs caused by fibre collisions may bias the resulting CG samples. We therefore assessed its effect using mock catalogues. In Sect.~\ref{apx:0fib}, we compare the CGs identified in two DESI DR1 mock catalogues: a full catalogue and one that includes fibre-collision incompleteness. 
Under the adopted collision model, this incompleteness reduces the number of recovered CGs to approximately half of the number identified in the full catalogue (see Fig.~\ref{appfig:03}). However, nearly 90\% of the systems identified in the incomplete catalogue can be fully or partially associated with CGs in the full catalogue, indicating high purity. Moreover, the samples obtained from the two catalogues show very similar distributions of CG properties, both overall and as a function of redshift, and the reduction in the CG space density is nearly independent of redshift (see Figs.~\ref{appfig:04} and \ref{appfig:06}). These tests show that, although fibre collisions substantially reduce the size of the CG sample identified in DESI DR1 and may also cause some galaxy members to be missed, the recovered sample is representative of the full sample for the properties examined here. We note that these mock-based tests are used only as a validation; no correction for fibre-collision incompleteness was applied to the observational samples.

\begin{figure}
    \centering
    \includegraphics[width=0.8\linewidth]{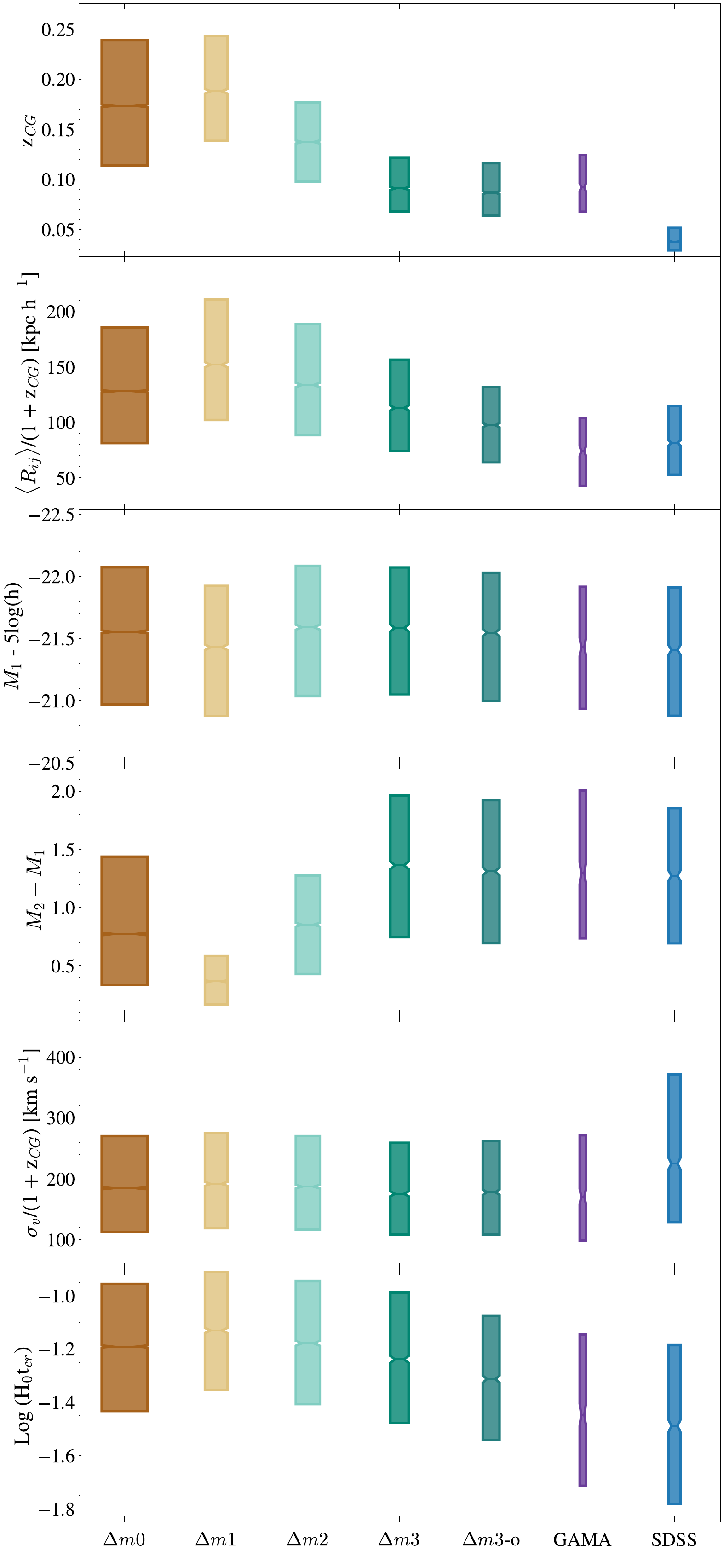}
    \caption{Boxplot diagrams of the CG properties. From top to bottom: redshift, median projected distance between galaxies, absolute $r$-band magnitude of the brightest galaxy, difference in absolute $r$-band magnitude between the two brightest galaxies, group velocity dispersion, and dimensionless crossing time. The size of each boxplot is proportional to the number of objects in each sample, while the notches are the 95\% confidence interval for the medians \citep{chambers+83}.}
    \label{fig:4}   
\end{figure}

\section{Analysis of compact group properties}
\label{sec:props}
We measured several group properties that will be used to compare the different CG samples. These properties are:
\begin{itemize}
    \item $z_{\rm CG}$: biweight median of the redshifts of the galaxy members (Eq. 5 from \citealt{Beers+90}).
    \item $\langle R_{ij}\rangle$/(1+$z_{\rm CG}$): median of the projected separations between galaxy members. 
    \item $M_{1}$: rest-frame absolute magnitude in the r-band of the brightest galaxy of the group, expressed as $M_{1} - 5\log(h)$. 
    \item $M_2-M_1$: difference in absolute magnitude between the brightest and second-brightest galaxy members.
    \item $\sigma_v$/(1+$z_{\rm CG}$): radial velocity dispersion of the group, computed with the gapper estimator \citep{Beers+90}, and applying the correction suggested by \cite{eke+04}. 
    \item $H_0t_{\rm cr}$: dimensionless crossing time, computed as $100\,h\pi\langle R_{ij} \rangle / (2\sqrt{3}\sigma_v)$.
\end{itemize}

In Fig.~\ref{fig:4}, we show boxplot diagrams of the distributions of the properties listed above. The flux limit of the brightest galaxy changes with the magnitude gap criterion. Moving from $\Delta m3$ to $\Delta m2$ and $\Delta m1$, CGs whose brightest galaxy is fainter by one and two magnitudes, respectively, are included. As a result, the depth of the samples increases as the magnitude gap decreases. In addition, there is a small increase in the projected separation between galaxies as the gap decreases, while the brightest galaxies become slightly fainter. The velocity dispersion remains approximately constant as a function of the magnitude gap, while the dimensionless crossing time exhibits a slight shortening as the gap increases.

For comparison, in this figure we include previous CG catalogues available in the literature. \cite{zandivarez+22} produced a CG catalogue in SDSS DR16 ($r_{\rm lim}=17.77$) using a Hickson-like algorithm with observer-frame $\mu_{\rm lim}=26.33$ mag arcsec$^{-2}$, $V_{\rm lim}=1000$ km s$^{-1}$, and a three-magnitude gap. \cite{zandivarez+24} presented a CG catalogue in the GAMA survey ($r_{\rm lim}=19.70$), also using a Hickson-like algorithm with different parameter values, although here we only show their identification obtained with observer-frame $\mu_{\rm lim}=26.33$ mag arcsec$^{-2}$, $V_{\rm lim}=500$ km s$^{-1}$, and a three-magnitude gap. The characteristics of these identifications are also included in Table~\ref{tab:1}. 

When comparing the $\Delta m3$-o sample with these previous samples, SDSS, GAMA, and DESI have different apparent magnitude limits ($r_{\rm lim}=17.77$ in SDSS, $r_{\rm lim}=19.70$ in GAMA, and $r_{\rm lim}=19.50$ in DESI), leading to differences in the flux limit of the brightest galaxy in the CG searching algorithm. 
The flux limit of the SDSS is almost two apparent magnitudes brighter than the limit in DESI and GAMA.
As a consequence, CG in GAMA and DESI reach intermediate redshifts (medians of 0.09 and 0.08, respectively), while SDSS only reaches the local Universe (median of 0.03). In addition, CG galaxies in the SDSS and GAMA samples present smaller projected separations than those in this work ($\sim 20$ kpc h$^{-1}$ smaller in median), and therefore shorter crossing times. 
Moreover, we can see the effect of changing the velocity limit in the comparison with SDSS. There is a slight increase in the velocity dispersion of the SDSS sample, reflecting its higher $V_{\rm lim}$. The inclusion of more distant interlopers might also explain partially the smaller projected separation between their galaxies.
However, all the other independent properties remain indistinguishable.

\begin{figure}
    \centering
    \includegraphics[width=0.9\linewidth]{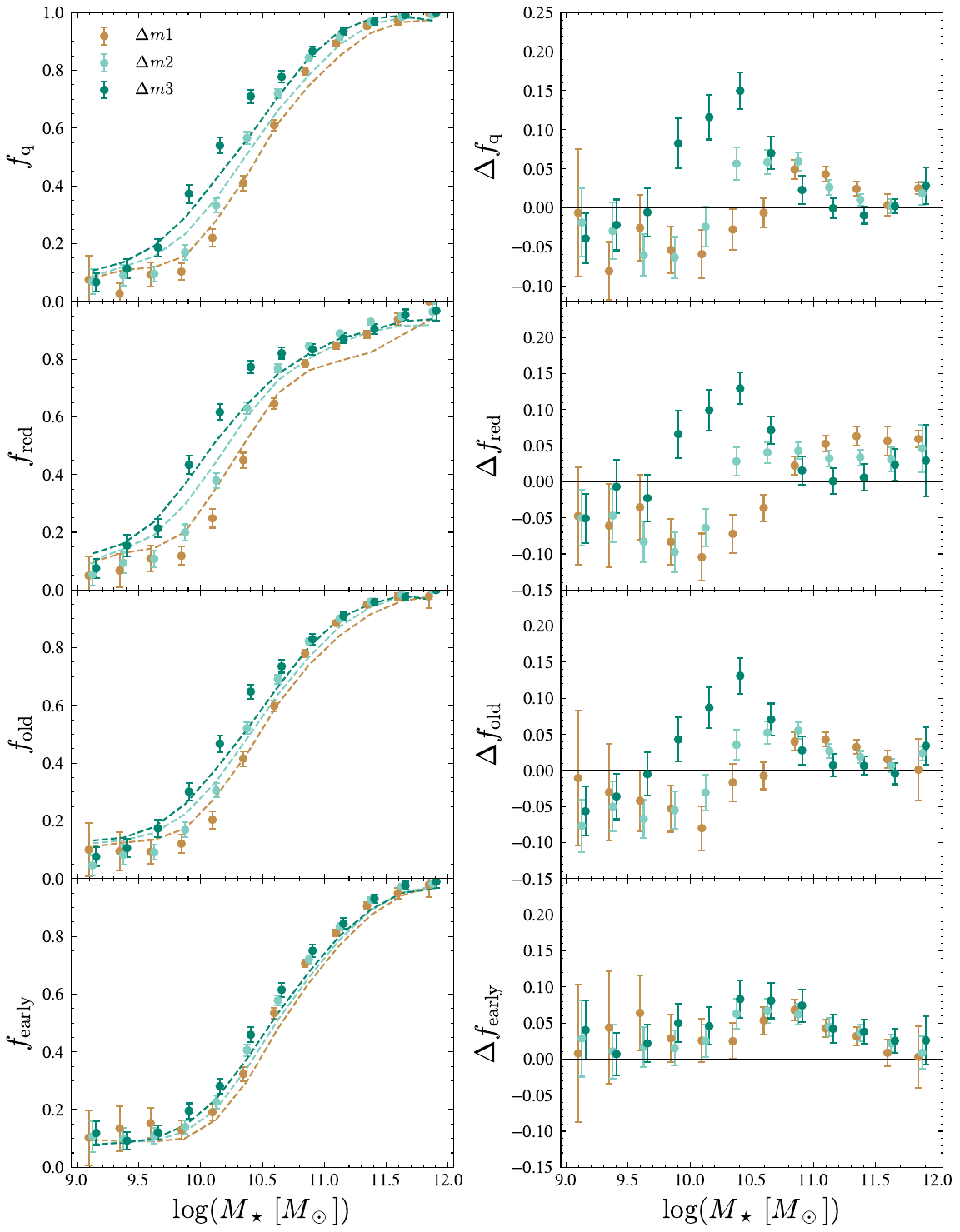}
    \caption{Fractions of quenched, red, old and early galaxies as a function of galaxy stellar mass (left panels). 
    The dashed curves show the corresponding fractions for galaxies in the control samples matched in redshift and stellar mass.
    Error bars show the binomial 95\% confidence interval for the fractions, computed as $\pm 1.96 \sqrt{f(1-f)/N}$, where $f$ is the fraction and $N$ is the number of galaxies per bin. 
    The right panels show the difference between the fractions measured in each CG sample and those measured for the control samples ($\Delta f_i$ = $f_i(CG \, gals)-f_i(control \, gals)$). 
    }
    \label{fig:5}   
\end{figure}

\begin{figure}
    \centering
    \includegraphics[width=0.9\linewidth]{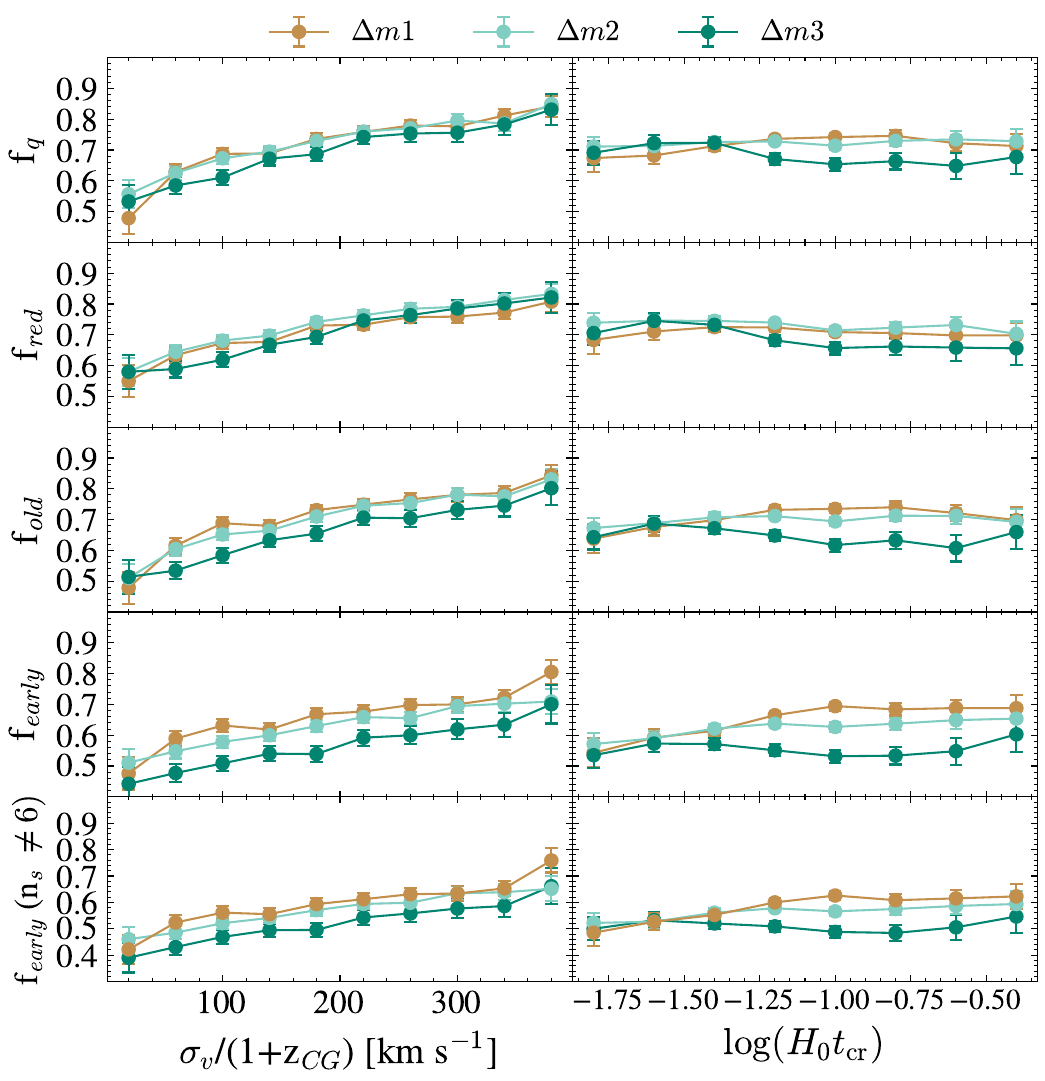}
    \caption{
    Fraction of quenched, red, old and early galaxies per bin of velocity dispersion (left column) and dimensionless crossing time (right column). The bottom panels show the fraction of early-type galaxies excluding those with Sérsic index equal to 6.
    }
    \label{fig:6}   
\end{figure}

\subsection{The behaviour of different galaxy populations within compact groups}
\label{sec:galpop}
One way to understand the evolution of galaxies within CGs is to quantify the fraction of a given galaxy population that may have been affected by inhabiting these systems. In particular, indicators such as colour, star formation activity, age and concentration allow us to identify galaxies that have undergone transformations driven by their surrounding environment. 
Hence, we selected quenched galaxies based on the sSFR limit to calculate the fraction of quenched galaxies ($f_q$). In addition, we used the galaxy rest-frame colour $g-r$ to calculate the fraction of red galaxies ($f_{\rm red}$), the D$_n$4000 index to derive the fraction of galaxies dominated by old stellar populations ($f_{\rm old}$), and the Sérsic index $n_s$ to estimate the fraction of early galaxies ($f_{\rm early}$). The limiting values of these parameters to select the different galaxy populations are described in Sect.~\ref{sec:samples}.

First, we studied the fraction of these galaxy populations as a function of galaxy stellar mass (left column of Fig.~\ref{fig:5}). The same trend is visible in all these populations: the fractions of quenched, red, old and early galaxies increase with stellar mass. Although these parameters trace different physical properties, they are known to be closely related (see for instance, the bottom panels of Fig.~\ref{fig:2}), so that galaxies with low sSFR tend to be redder, host older stellar populations and tend to be more spheroidal (early).  

Regarding the dependence on the magnitude gap $\Delta m$,  a direct comparison among the three samples is not straightforward because each catalogue reaches a different maximum redshift, and the galaxy populations may themselves depend on redshift. This is explored in the next section. The higher fractions of red, quenched, and old galaxies observed at intermediate stellar masses in the $\Delta m3$ sample may therefore reflect its lower-redshift distribution. 
 
We then assess whether galaxies in CGs show different evolutionary signatures from those of the full DESI DR1 galaxy sample. 
For each sample of CG galaxies, we constructed a control sample drawn from the DESI parent catalogue, excluding all CG members and galaxies without reliable estimates of stellar mass, sSFR, Sérsic index or Dn4000. The control samples were jointly matched to the redshift and stellar-mass distribution of the CG galaxies to ensure that, within each stellar-mass bin, CG and control galaxies have the same redshift distribution.

In the left column of Fig.~\ref{fig:5}, the dashed lines show the fractions measured for the control samples.
We observed some offsets for the fractions of these galaxies in CGs depending on the sample. 
To quantify these offsets, the right column of Fig.~\ref{fig:5} shows the differences between the fractions of quenched, red, old and early-type galaxies in CGs and those measured for their control galaxy sample. 
With the exception of the early-type fraction, the fractions in the $\Delta m3$ sample 
exceed in 10 -- 15\% those in their control sample at intermediate masses ($10^{9.5} - 10^{11} \cal{M}_\odot$). This behaviour is consistent with \cite{coenda+15}, who found older stellar populations and lower sSFRs in CG galaxies than in loose groups and the field below $10^{10.5}\cal{M}_\odot$, but no differences at higher masses.
By contrast, in the $\Delta m2$ and $\Delta m1$ samples, the fractions appear to be lower than those in their respective control samples by about 5\% below $10^{10.5} \cal{M}_\odot$; 
above $10^{11} \cal{M}_\odot$, they tend to exceed the control fractions, but by less than 5\%. For early-type galaxies, all samples show fractions above those of their controls, with the largest excess (5--10\%) occurring at around $10^{10.5} \cal{M}_\odot$. These differences correspond to an excess relative to these control samples, which also include galaxies in loose groups and clusters, and should not be interpreted as an effect uniquely attributable to the CG environment.

On the other hand, several previous studies \citep{Hickson92,ribeiro+98,pompei+12,moura+20,liu+22} have shown that CGs with the shortest crossing times display the lowest fraction of spiral galaxies, while larger fractions of spirals are observed in CGs with the longest crossing times. This result has also been reported in studies of less dense environments, such as loose galaxy groups \citep{ai+18}. 
In terms of star formation efficiency, these results suggest a scenario in which very dense environments, such as those present in very small CGs (with the shortest crossing times), are expected to have the lowest fraction of spirals, which are usually associated with star-forming galaxies. In other words, these galaxy systems are expected to be more efficient at suppressing star formation in galaxies than less dense environments.
Recent studies have claimed results in this direction, finding a decreasing fraction of early type galaxies as a function of the crossing time, as well as a rising fraction of the same type of galaxies as a function of velocity dispersion \citep{montaguth+25}.   
In the previous work on CGs at intermediate redshifts in GAMA, \cite{zandivarez+24} performed a similar analysis and found an almost constant fraction of red galaxies with crossing time, while the quenched population showed only a noisy indication of a larger fraction at the shortest crossing times. 

\begin{figure}
    \centering
    \includegraphics[width=0.9\linewidth]{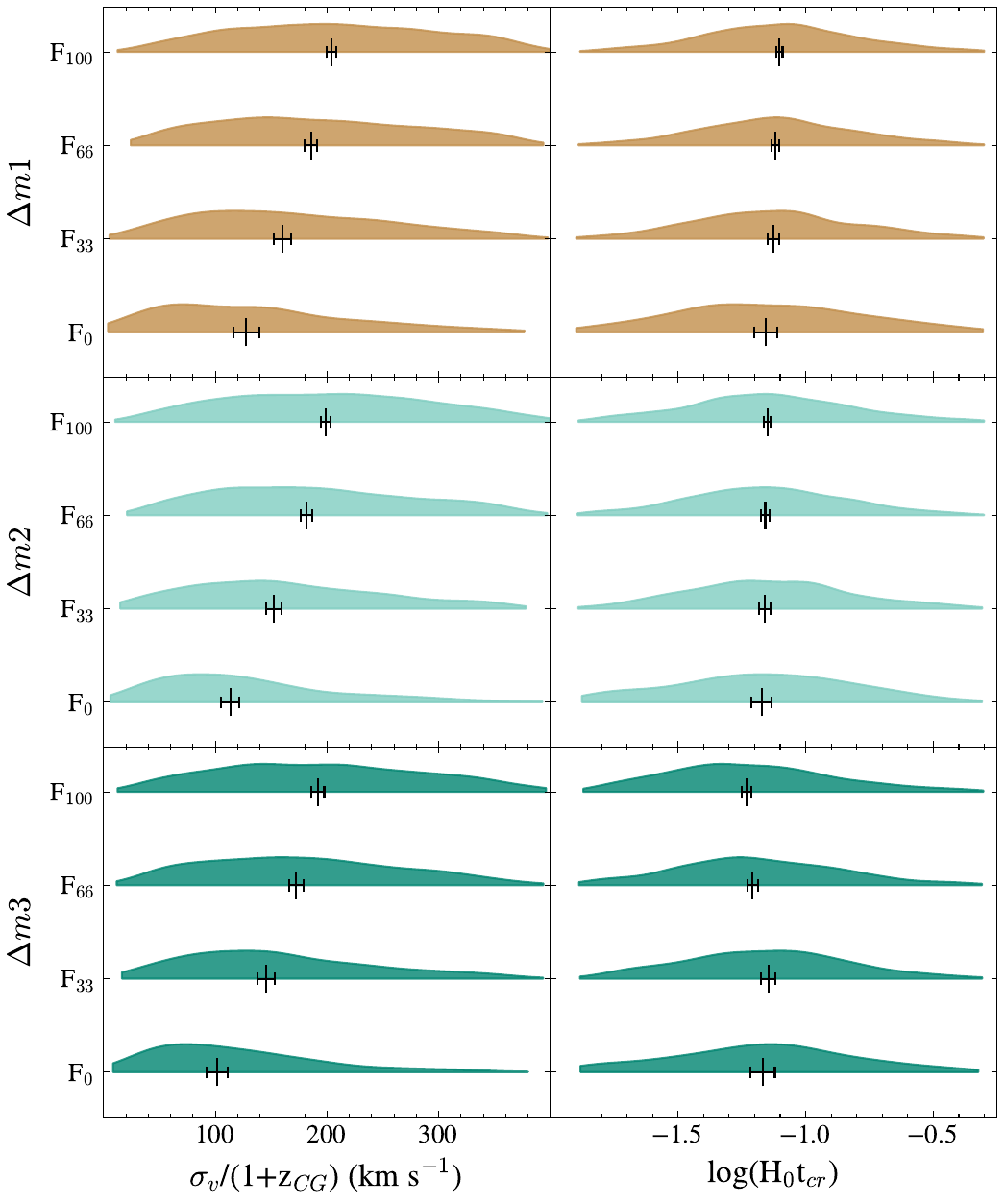}
    \caption{Distribution of velocity dispersions and dimensionless crossing times for different subsamples of CG defined using their fraction of quenched galaxies. The median of each distribution is shown as a black vertical bar and its associated 95\% confidence interval is shown as a horizontal bar \citep{chambers+83}. The subsamples are defined according to the fraction of quenched galaxies for each CG: $F_0$ ($0\le f_q<0.25$), $F_{33}$ ($0.25\le f_q<0.50$), $F_{66}$ ($0.50\le f_q<0.75$) and $F_{100}$ ($0.75\le f_q \le 1.00$). Table~\ref{tab:medians} quotes the medians and 95\% CI for all the different galaxy populations. 
    }
    \label{fig:7}   
\end{figure}

Therefore, using our samples of galaxies in CGs from DESI DR1, we explore whether these new CG samples reproduce the previous results. 
In Fig.~\ref{fig:6}, we analyse the fractions of quenched, red, old, and early-type galaxies as a function of velocity dispersion and crossing time of their host CGs.
The quenched, red, old, and early-type galaxy populations dominate among CG members, with fractions above 50\% across all the ranges of velocity dispersions and crossing times. 
Regarding the dependence of these fractions on CG velocity dispersion, we find that they increase with increasing velocity dispersion. The differences in the percentage between the extreme velocity dispersion bins are of the order of 20\%.
By contrast, the fractions of these galaxy populations display a little variation ($\sim 10\%$ or less) over the full range of crossing times. The distribution of Sérsic indices shows an accumulation of galaxies at $n_s  = 6$ (Fig.~\ref{fig:2}), close to the upper limit allowed by the fitting code ($n_s =6.3$). These values may result from poorly constrained fits, for instance for galaxies with angular sizes comparable to the PSF. Although such galaxies are unlikely to have $n_s < 2.5$, we repeated the analysis excluding them (bottom panels of Fig.~\ref{fig:6}) and found that the trends of the early-type fraction remain unchanged.

To assess the significance of trends in the fractions of different populations as functions of velocity dispersion or dimensionless crossing time, we fitted a binomial logistic regression model (a generalised linear model, GLM, with a logit link; \citealt{glm}), weighted by the number of objects in each bin, using an iteratively reweighted least-squares (IRLS) method. We assessed the significance of each trend using a likelihood-ratio test (LRT) that compared the model with a free slope with a null model assuming a constant fraction. We estimated the total change in each fraction ($\Delta f$) across the velocity dispersion or the dimensionless crossing time range using a parametric bootstrap. Table~\ref{tab:logit} lists the values of $\Delta f$, their corresponding 95\% confidence intervals, and the p-values obtained from the LRT. 
The tests indicate that the fractions of all galaxy populations increase with increasing velocity dispersion, regardless of the $\Delta m$ value of the CG sample. By contrast, the results as a function of crossing time are less uniform. Some trends are statistically significant, whereas others are not ($p$-values below or above 0.05), and the fractions may either increase or decrease depending on the galaxy population and CG sample. A common feature is that the changes in fraction are generally small. The largest changes only slightly exceed 10\% and occur mainly in the $\Delta m3$ sample. We therefore find no consistent trend in the fractions as a function of crossing time; any dependence is weaker than that observed with velocity dispersion. Notice, however, that the uncertainties in Table~\ref{tab:logit} treat galaxies as independent, ignoring correlations among members of the same group, so the quoted significances should be regarded as approximate.

Another way to analyse the dependence of the different galaxy populations with the properties of their host CGs that is found in the literature (e.g., \citealt{montaguth+25}) is to examine whether systems with a given fraction of a given population occupy a particular range of velocity dispersion or crossing time. 
Therefore, we compute the fraction of a given population in each CG. A fraction of 1 or 0 means complete type-concordance among the galaxy members. However, because these CG samples are dominated by galaxy triplets, the fraction of galaxies of a given type within an individual group is, in most cases, quantised in thirds (i.e. $f=0$, 0.33, 0.66, or 1). 
Hence, we constructed CG subsamples according to their fractions of quenched, red, old, or early-type galaxies using four intervals: $F_0$ for $0 \leq f < 0.25$, $F_{33}$ for $0.25 \leq f < 0.50$, $F_{66}$ for $0.50 \leq f < 0.75$, and $F_{100}$ for $0.75 \leq f \leq 1$. Figure~\ref{fig:7} shows the distribution of velocity dispersions and crossing times for each CG subsample classified according to the fraction of quenched galaxies. In Table~\ref{tab:medians} we quote the medians and confidence intervals of the distributions of velocity dispersion and crossing times for all the subsamples of CGs classified according to the fractions of the different galaxy populations (quenched, red, old, and early). Two samples are statistically different if the confidence intervals of the medians do not overlap. 
Consistent with the analysis from Fig.~\ref{fig:6}, the velocity dispersion distributions differ systematically, shifting towards higher values from the lowest- to the highest-fraction subsamples and the median velocity dispersion shows an increasing value for subsamples with higher fractions of quenched, red, old, or early-type galaxies. Taking the confidence intervals of the medians into account, these differences are statistically significant, with offsets between the two extreme subsamples, $F_{100}$ and $F_0$, of roughly 70--100 km s$^{-1}$. 
By contrast, the crossing-time distributions show only very small differences, both in shape and in median value. Almost in all cases, the differences between their medians are not statistically significant once the corresponding confidence intervals are considered. 

In summary, the fractions of the different galaxy populations explored in this work increase with the velocity dispersion of their host CGs in all samples. The trends with crossing time are weaker and sample-dependent: they are significant for the $\Delta m3$ sample, where the fractions of evolved galaxies are higher in CGs with shorter crossing times, as reported in previous studies, but not consistently in the other samples. These results are descriptive and are intended to allow comparison with previous works. We do not attempt to establish whether these trends are independent of stellar mass, redshift, or other group properties. We also note that velocity dispersions and crossing times are noisy estimates for systems with few members, that crossing time is derived from projected separation and velocity dispersion.

\subsection{Local compact group space density}
Previous works have provided different estimates of the space density of CG catalogues.  Usually, the space density is computed within the median distance of the sample (i.e., roughly the distance at which the sample appears to be fairly complete) and is estimated as
$$\eta_z(<z)= \frac{3N(<z)}{\Omega \, d_z^3}$$ 
where $N(<z)$ is the number of CGs up to a given redshift $z$, $d_z$ is the comoving distance for that redshift, and $\Omega$ is the solid angle of the sample, producing a space density in h$^{3}$ Mpc$^{-3}$ units. 

\cite{DiazGimenez&Mamon10} estimated a logarithmic space density of $-5$ for the Hickson CG sample up to 90 $h^{-1}$ Mpc, while their estimates for different mock SDSS catalogues yielded logarithmic space densities between $-3.7$ and $-4$. Later, \cite{DiazGimenez+12} obtained a logarithmic space density of $-4$ for CGs in the 2MASS catalogue up to 60 $h^{-1}$ Mpc, very similar to the value of $-3.9$ obtained for a CG sample identified in a mock catalogue. 
Also, \cite{DiazGimenez+20} performed a detailed study of several mock SDSS and 2MASS catalogues for different cosmologies and semi-analytical models, obtaining logarithmic space densities ranging from $-3.6$ to $-4.2$, also up to a distance of 60 $h^{-1}$ Mpc.
Since all these estimates were obtained for CG samples identified using criteria similar to those adopted for sample $\Delta m3$, we calculated the space density of CGs in the DESI DR1 $\Delta m3$ sample. We obtain logarithmic space densities of 
$-3.56\pm 0.11$ and $-3.34\pm 0.04$
up to distances of 60 and 90 $h^{-1}$ Mpc, respectively. These values are broadly consistent with previous space density estimates. 
We note that these values were not corrected for fibre-collision incompleteness. According to our mock tests (Appendix~\ref{apx:0fib}), this incompleteness reduces the number of CGs by a factor of $\sim0.6$, so the values quoted above should be regarded as lower limits, with true densities up to $\sim0.2$ dex higher.
Regarding the comparison with previous catalogues, it is worth noting that the catalogues considered here have different apparent magnitude limits, which makes a direct comparison difficult. 

\begin{figure}
    \centering
    \includegraphics[width=\linewidth]{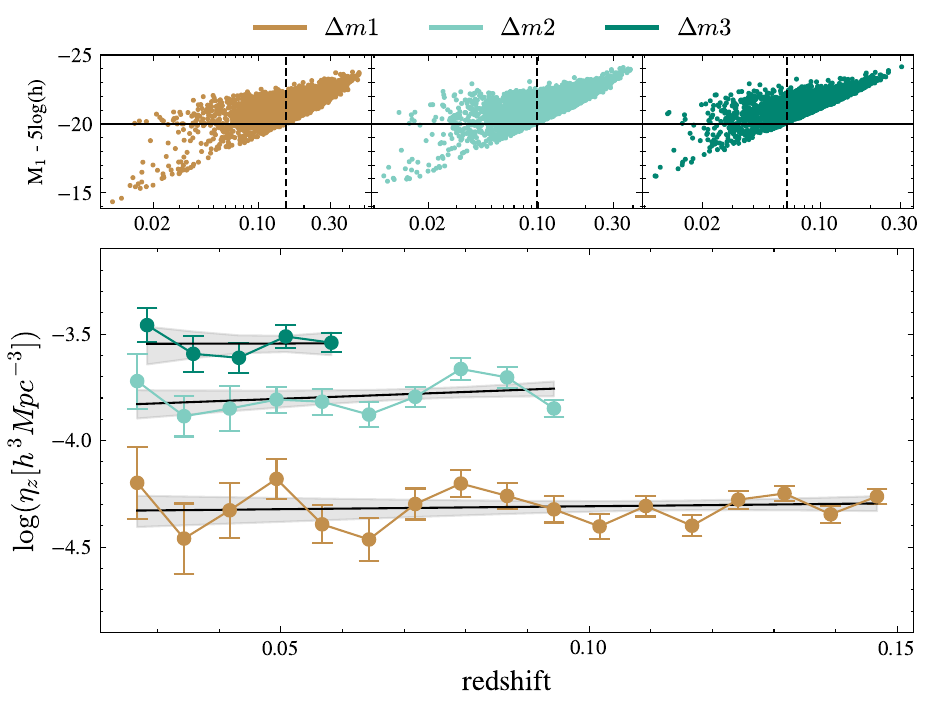}
    \caption{Space density of CG in DESI DR1 per bin of redshift. Upper panels: absolute magnitude of the brightest galaxy, as a function of redshift for the different CG samples. The horizontal line indicates the adopted magnitude limit, (M$_1$-5$\log(h)$=-20), while the vertical dashed line marks the maximum redshift used to define each volume-limited sample.
    Lower panel: CG space density as a function of redshift for each volume limited CG sample. 
    Error bars are estimated by bootstrap resampling of sky regions, hence they include the contributions of spatial clustering, cosmic variance and Poisson noise.
    The black solid lines represent the Poisson GLM linear fit and the shade areas correspond to the confidence interval for the fits. 
    }
    \label{fig:8}
\end{figure}

\subsection{Compact groups as a function of redshift}
\label{sec:cg_redshift}
The depth of DESI allows us to perform a more detailed analysis of the variation of CG properties as a function of redshift. 
To overcome the inherent selection biases due to dealing with flux-limited samples, we construct volume-limited subsamples. We select CGs whose brightest galaxy has an absolute magnitude brighter than $M_r - 5\log(h) = -20$, and impose maximum redshift limits of $0.063, 0.098, 0.151$ and $0.228$, obtaining samples of 567, 1306, 1360, and 14970 CGs for the $\Delta m3$, $\Delta m2$, $\Delta m1$, and $\Delta m0$ samples, respectively.  

It is precisely the depth of the samples that allows us to study the evolution of space density with distance, which was not possible in previous works. The space density as a function of redshift, $\eta_z$, is computed in spherical shells at a given redshift and it is shown in the lower panel of Fig.~\ref{fig:8}.
Mock tests show that fibre-collision incompleteness reduces the CG space density by a nearly constant factor over the redshift range analysed (see Appendix~\ref{apx:0fib}); we therefore did not apply any redshift-dependent correction.
We observe a roughly constant behaviour of the density with redshift (almost within 1 $\sigma$ error). 
The space density of the $\Delta m1$ sample is lower than that of the $\Delta m2$ and $\Delta m3$ samples at all distances, reflecting the lower probability of identifying systems with at least three galaxies of very similar brightness. 

To statistically assess the trends in space density with redshift, we fitted a GLM following an approach similar to that used for the galaxy fractions in Sect.~\ref{sec:galpop}. Because the response variable is a number density, we used a Poisson GLM with a log link and the logarithm of the bin volume as an offset. Table~\ref{tab:denz} lists the fitted parameters, the p-values obtained from an LRT comparing the model with a free slope with the null model of a constant rate, and the total change in the logarithm of the space density between the extremes of the redshift range, together with its corresponding 95\% confidence interval. The fits are shown as solid black lines in Fig.~\ref{fig:8}, while the shaded regions indicate the 95\% confidence intervals estimated using a parametric bootstrap. The fitted models reproduce the measured densities well, and the resulting p-values, all of which are greater than 0.05, provide insufficient evidence to reject the hypothesis of a constant space density with redshift. In addition, the values of $\Delta \log(\eta)$ correspond to density variations of 1, 12, and 7\% for the $\Delta m1$, $\Delta m2$, and $\Delta m3$ samples, respectively. 
We also fitted a constant model to $\log\eta(z)$ using generalised least squares and the full covariance matrix between redshift bins, estimated by bootstrap resampling of sky regions (see Appendix~\ref{apx:0fib} for details). We assessed the goodness of fit with a $\chi^2$ test with $N_{\rm bin}-1$ degrees of freedom. The resulting uncertainties account for Poisson noise, spatial clustering, and cosmic variance on scales up to the size of the resampled regions, as well as for correlations between redshift bins induced by large-scale structure. For all samples, the resulting $p$-values indicate that a constant space density cannot be rejected (see Table~\ref{tab:denz}). Thus, we find no significant evolution in the CG space density within the uncertainties over the redshift range analysed.

\begin{figure}
    \centering
    \includegraphics[width=\linewidth]{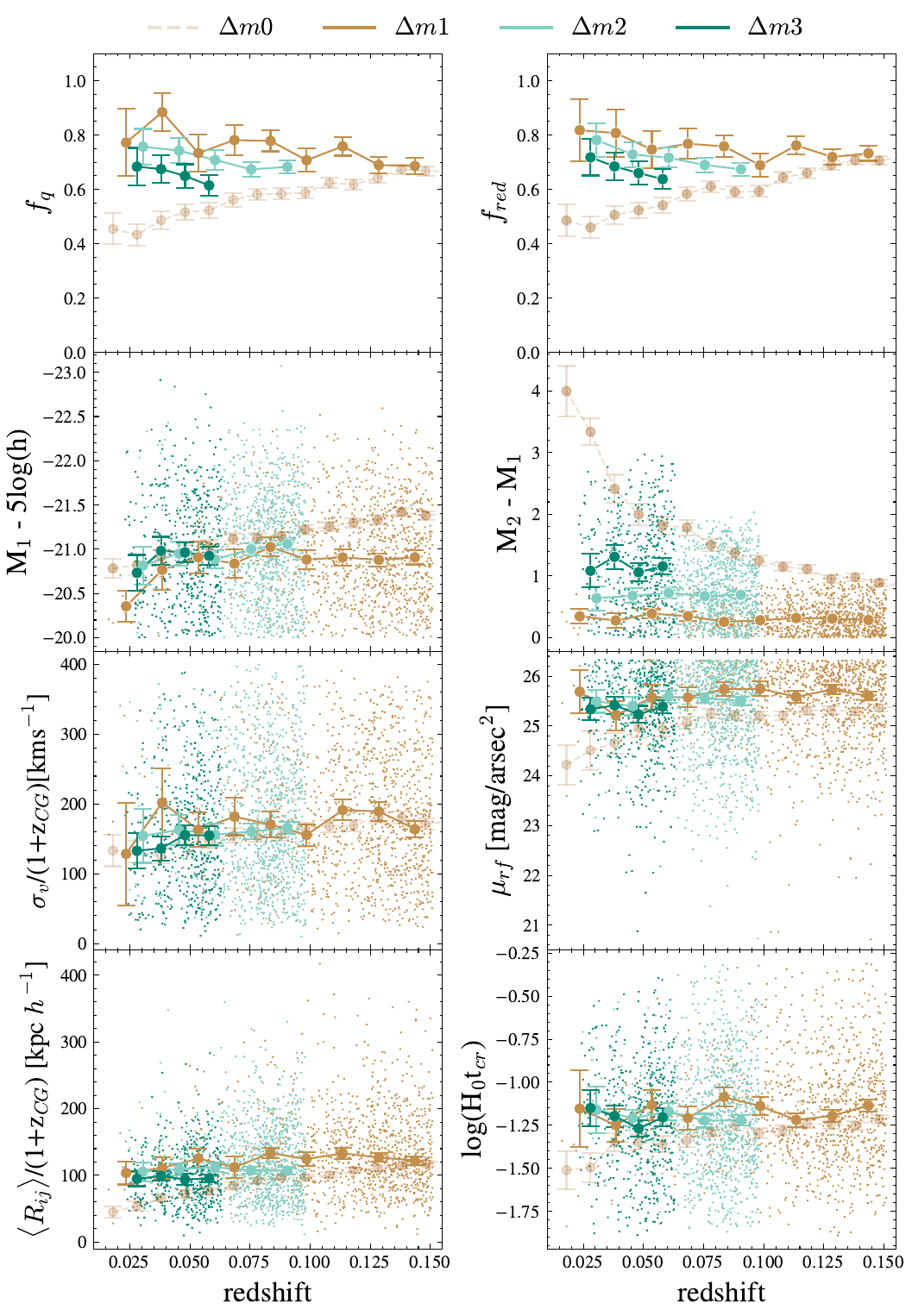}
    \caption{CG properties as a function of redshift for volume-limited samples. 
    Points show the individual CGs, dots represent the median values per bin, while error bars show the 95\% confidence intervals for the median \citep{chambers+83}. $\Delta m2$ and $\Delta m1$ sample bins are slightly shifted to the right and left, respectively, to minimise the overlap between points and error bars. }
    \label{fig:9}
\end{figure}

We also studied the evolution of several CG properties as a function of redshift. 
We first analysed the fractions of quenched and red galaxies as a function of redshift. We note that these fractions were not computed for individual CGs; instead, they were estimated using all member galaxies in each redshift bin.
These fractions are shown in the upper panels of Fig.~\ref{fig:9}. To assess the significance of the trends in $f_q$ and $f_{red}$ across the redshift bins, we performed an analysis similar to that applied to the fractions shown in Fig.~\ref{fig:6}. Specifically, we fitted a GLM with a logit link and assessed the significance of each trend using an LRT.
The upper rows of Table~\ref{tab:spearman} list the values of $\Delta f$, their corresponding 95\% confidence intervals, and the p-values obtained from the LRT. Overall, the tests indicate decreasing trends with redshift in both $f_q$ and $f_{red}$ for the $\Delta m1$, $\Delta m2$, and $\Delta m3$ samples.

The evolution of other group properties are also shown in Fig.\ref{fig:9}. The dots show the median of the CG properties per bin of redshift. 
For all these properties, we do not find significant evolutionary trends
for the $\Delta m1$, $\Delta m2$, and $\Delta m3$ samples.
We tested for residual dependences between redshift and the group properties in each of the volume-limited subsamples using the Spearman rank correlation test. As summarized in Table~\ref{tab:spearman}, none of the correlation coefficients is statistically significant ($p\ge0.1$ in $\Delta m1$, 2 and 3 cases), and the corresponding median trends in bins of redshift (Fig.~\ref{fig:9}) are consistent with being flat. We therefore find no evidence that our results are driven by residual redshift-dependent selection effects within the volume-limited samples.
In this plot and table, we also included the results for the $\Delta m0$ sample. Strong and highly significant correlations between redshift and all the properties are observed.
However, this sample is inhomogeneous, as no constraint is imposed on the brightness of the brightest galaxy. As a result, these trends are due to selection effects associated with the flux-limit criterion, rather than reflecting intrinsic physical evolution, and therefore the results should be interpreted with caution.

\section{Summary and conclusions}
\label{sec:concl}
In this work, we present the first set of catalogues of compact groups of galaxies (CGs) identified using the first public data release of the Dark Energy Spectroscopic Instrument survey (DESI DR1, \citealt{desi}). Using the Bright Galaxy Survey, we built a deep and homogeneous spectroscopic sample that enables the study of CGs beyond the local Universe.

To construct these catalogues, we applied Hickson-like criteria while also exploring different values of the magnitude-gap parameter $\Delta m$, building four distinct samples: $\Delta m3$, $\Delta m2$, $\Delta m1$, and $\Delta m0$. These choices in the identification algorithm allowed us to build CG samples with varying depths, extending the study of CGs into the intermediate-redshift regime. These samples contain between 3\,600 and 22\,000 systems, reaching maximum redshifts from 0.25 to 0.43. In addition, these systems are distributed over a much larger sky area than previous intermediate-redshift catalogues. In particular, the $\Delta m3$ sample, which contains 3\,591 CGs, represents an increase of approximately a factor of eight\footnote{This reflects both the larger sky area and the use of $\mu_{\rm rf}$} relative to the catalogue constructed by \cite{zandivarez+24} using the GAMA spectroscopic survey \citep{gama}. 
Given the incompleteness of DESI DR1, the catalogues presented here should not be regarded as complete. 
Nevertheless, our tests with mock catalogues, which model the fibre-collision incompleteness of DESI DR1, show that the identified samples have high purity and reproduce the distributions and redshift trends of the properties examined here. No correction for this incompleteness was applied to the observational samples.
We also note that the CGs have not been inspected individually. Such an inspection could further refine the catalogues by identifying object misclassifications and potential galaxy members missed because of fibre collisions.

Using these samples, we analysed several dynamical and photometric properties of the CGs, including velocity dispersion, surface brightness, median projected separation between galaxies, absolute magnitude of the brightest galaxy, and dimensionless crossing time, among others. We also studied the properties of member galaxies using star formation and stellar population indicators such as the D$_n$4000 index, sSFR, rest-frame $g-r$ colours and Sérsic index. The main results obtained in this work can be summarised as follows:

\begin{itemize}
    \renewcommand{\labelitemi}{$\blacktriangleright$}

    \item Analysing the properties of each CG sample, we find that most properties behave similarly across samples with different $\Delta m$ values, except for those that directly depend on this identification parameter. In particular, moving from $\Delta m1$ to $\Delta m3$ leads to closer samples with slightly smaller projected galaxy separations and brighter galaxies.

    \item The fractions of quenched, red, old and early-type galaxies increase with galaxy stellar mass, reproducing the well-known galaxy evolution trends. 
    In the range of $10^{9.5}-10^{11}$ $M_\odot$, the measured fractions in CGs only in the $\Delta m3$ sample exceed those observed in the control galaxy samples, achieving an excess of between 10\% to 15\%.

	\item  We find that the fractions of the different galaxy populations studied here increase with the velocity dispersion of their host CGs. In particular, CGs dominated by more evolved galaxies (quenched, red, old, or early-type systems) tend to have larger velocity dispersions. The trends with crossing time are weaker and sample-dependent. These trends are descriptive and may partly reflect correlations with other properties.

    \end{itemize}

  Given the depth reached by the CG samples, we investigated the possible variation of the CG properties as a function of redshift. To this end, we constructed volume-limited samples by adopting a limiting absolute magnitude in the $r$ band of $-20+5\log(h)$: 
\begin{itemize}
    \renewcommand{\labelitemi}{$\blacktriangleright$}
        \item We firstly studied the space density of CGs. 
        Our estimates of the space density in the local Universe are consistent with previous determinations \citep{DiazGimenez&Mamon10,DiazGimenez+12,DiazGimenez+20}. In addition, in the analysis of the behaviour of the space density as a function of redshift no statistically significant evolution was detected over the sampled redshift range within the uncertainties. This implies that the space density of CGs seems to display almost no variation beyond the local Universe. 

        \item We find evolution of the fraction of evolved galaxies in CGs with redshift, with an increasing fraction of evolved galaxies towards redshift zero.

        \item When analysing different CG properties as a function of redshift, we do not find significant evolutionary trends. These results are consistent with previous findings obtained by \cite{zandivarez+24}.  
        \item Several properties display some evolution with redshift for the CG sample constructed without a magnitude-gap restriction. However, these behaviours are likely caused by the intrinsic inhomogeneities of this sample, which become more evident when performing these analyses.  
    \end{itemize}

This work enables the study of CGs beyond the local Universe using statistically significant samples. These catalogues may help address the long-standing question of CG survival. Because CG members are expected to merge within a few crossing times, some authors have argued that the abundance of CGs over cosmic time could constrain the efficiency of dynamical friction and, consequently, the role of dark matter haloes (e.g. \citealt{kroupa+10,kroupa12,kroupa15}). Our volume-limited samples show no significant evolution in CG space density up to $z\sim0.15$, corresponding to lookback times of $\sim$2 Gyr. However, a nearly constant abundance alone cannot distinguish between the survival of individual systems and a balance between the formation of new CGs and the merging of existing ones. Addressing this question will require comparisons with mock catalogues based on different cosmological and galaxy formation models that incorporate the DESI selection function. The catalogues presented here provide an observational basis for such comparisons.

In conclusion, this work presents the largest catalogues of compact groups of galaxies identified using Hickson criteria currently available at intermediate distances. 
They provide a valuable opportunity to explore how the properties of compact groups and their member galaxies evolve over cosmic time, while enabling direct comparisons with results obtained in the local Universe. 
In future work, we will examine the effect of the large scale environment on these samples of compact groups.
We expect these catalogues to serve as a useful resource for future studies aimed at improving our understanding of the role of compact groups in galaxy evolution. 

\section*{Data availability}
Full Tables \ref{tab:A1} and \ref{tab:A2} are available at the CDS. 

\begin{acknowledgements}
The authors would like to thank the referee for their comments which helped to improve the manuscript.
The authors acknowledge the use of Claude Sonnet 5 (Anthropic), Prism (OpenAI) and Gemini Notebook (Google) to assist with literature searches, drafting, and language editing during the preparation of this manuscript. The authors take full responsibility for all scientific content, analyses, and conclusions.\\
This research used data obtained with the Dark Energy Spectroscopic Instrument (DESI). DESI construction and operations are managed by the Lawrence Berkeley National Laboratory. This material is based upon work supported by the U.S. Department of Energy, Office of Science, Office of High-Energy Physics, under Contract No. DE–AC02–05CH11231, and by the National Energy Research Scientific Computing Center, a DOE Office of Science User Facility under the same contract. Additional support for DESI was provided by the U.S. National Science Foundation (NSF), Division of Astronomical Sciences under Contract No. AST-0950945 to the NSF’s National Optical-Infrared Astronomy Research Laboratory; the Science and Technology Facilities Council of the United Kingdom; the Gordon and Betty Moore Foundation; the Heising-Simons Foundation; the French Alternative Energies and Atomic Energy Commission (CEA); the National Council of Humanities, Science and Technology of Mexico (CONAHCYT); the Ministry of Science and Innovation of Spain (MICINN), and by the DESI Member Institutions: \url{www.desi.lbl.gov/collaborating-institutions}. The DESI collaboration is honored to be permitted to conduct scientific research on I’oligam Du’ag (Kitt Peak), a mountain with particular significance to the Tohono O’odham Nation. Any opinions, findings, and conclusions or recommendations expressed in this material are those of the author(s) and do not necessarily reflect the views of the U.S. National Science Foundation, the U.S. Department of Energy, or any of the listed funding agencies.\\
This research uses services or data provided by the SPectra Analysis and Retrievable Catalog Lab (SPARCL), which is part of the Community Science and Data Center (CSDC) program at NSF National Optical-Infrared Astronomy Research Laboratory. NOIRLab is operated by the Association of Universities for Research in Astronomy (AURA), Inc. under a cooperative agreement with the National Science Foundation.\\
This work has made use of CosmoHub, developed by PIC (maintained by IFAE and CIEMAT) in collaboration with ICE-CSIC. It received funding from the Spanish government (grant EQC2021-007479-P funded by MCIN/AEI/10.13039/501100011033), the EU NextGeneration/PRTR (PRTR-C17.I1), and the Generalitat de Catalunya.\\
We thank the authors of the SAM for making their model publicly available. The Millennium Simulation databases used in this paper and the web application providing online access to them were constructed as part of the activities of the German Astrophysical Virtual Observatory (GAVO).\\

This work has been partially supported by the Consejo Nacional de Investigaciones Científicas y Técnicas de la República Argentina (CONICET) and the Secretaría de Ciencia y Tecnología de la Universidad de Córdoba (SeCyT).\\
\end{acknowledgements}

\bibliographystyle{aa} 
\bibliography{refs} 

\clearpage
\appendix

\section{Testing CG identification with mock catalogues}
\label{apx:0}
In this appendix, we present two tests of CG identification performed using DESI DR1 mock catalogues. First, we examined the effect of 
replacing the observed-frame surface brightness with the rest-frame surface brightness to apply the compactness criterion. Second, since fibre collisions are one of the main sources of incompleteness in the DESI DR1 galaxy catalogue,  we assessed the impact of galaxies missed because of fibre collisions on the resulting CG sample.

\subsection{The mock catalogue}
\label{apx:0m}
We used galaxies generated by the semianalytical model of galaxy formation developed by \cite{Henriques+20} and run on the Millennium I simulation \citep{Springel+05}, rescaled to the Planck cosmology\footnote{Data available at \url{https://lgalaxiespublicrelease.github.io/index.html}}.
We constructed an all-sky mock lightcone from the simulation snapshots following the procedure described by \cite{jpas}. To account for the evolution of galaxy properties and large-scale structure, we stacked slices of a specified width from successive snapshots, each corresponding to a different cosmic epoch. We placed an observer in the simulated volume and computed galaxy redshifts by accounting for the expansion of the Universe and the line-of-sight component of each galaxy's peculiar velocity. We then applied the K-decorrection procedure described by \cite{DiazGimenez+18} to estimate observer-frame apparent magnitudes from the rest-frame absolute magnitudes provided by the simulation. Following previous studies, we selected only galaxies with stellar masses above $10^9\,\mathcal{M}_\odot$ \citep{Guo+11,knebe15,zandivarez+23}. The all-sky mock lightcone covers $z \leq 0.5$ and includes galaxies with observer-frame apparent magnitudes $r \leq 19.5$. From this all-sky lightcone, we extracted a mock catalogue that reproduces the completeness angular mask used in Sect.~\ref{sec:samples}. The resulting DESI DR1 mock catalogue comprises $2\,517\,342$ galaxies.

\subsection{Testing the adoption of rest-frame surface brightness to select CGs}
\label{apx:0mu}
The standard compactness criterion used to identify Hickson-like CGs sets a limit on the observer-frame surface brightness of the system (e.g., \citealt{Hickson82,McConnachie+09,DiazGimenez+12,DiazGimenez+18,zheng+20,zandivarez+22}). Since our samples extend beyond the local Universe, we modified the calculation of surface brightness to use the rest-frame value instead (see Sect.~\ref{sec:CGs}). This approach corrects the observer-frame surface brightness for cosmological dimming \citep{tolman30}, and for the K-corrections of the member\footnote{This correction is equivalent to 
compute the rest-frame surface brightness using the group physical properties:
$\mu_{\rm rf} \propto -2.5\log{(L_{\rm tot}/[\pi (\Theta_G \rm DA)^2])}$ with DA the angular diameter distance.}.
We therefore examined how the selection performed using observer- or rest-frame surface brightness affects the resulting CG sample.

\begin{table}
    \centering
    \caption{ Number of CGs identified in the DESI DR1 mock catalogues. The table compares identifications based on observed and rest-frame surface brightness in the full mock catalogue, and on rest-frame surface brightness in the mock catalogue with incompleteness due to fibre collisions.}
    \label{app:tab1}
    \begin{tabular}{lccccc}
        \hline\hline
        Sample & & \multicolumn{4}{c}{Number of CGs}\\
        \hline
        & & \multicolumn{2}{c}{Full mock} & & Mock catalogue \\
        & & \multicolumn{2}{c}{catalogue} & & with fiber collisions\\
        \cline{3-4}\cline{6-6}
        & & $\mu_{\rm obs}$  & $\mu_{\rm rf}$ & & $\mu_{\rm rf}$\\
        \hline
        $\Delta m3 $ & & $\ \,4314$  & $\ \,5951$ & & $\ \,3932$ \\
        $\Delta m2 $ & & $\ \,8566$  &      12918 & & $\ \,7823$ \\
        $\Delta m1 $ & & $\ \,7873$  &      14156 & & $\ \,7940$ \\
        $\Delta m0 $ & &      29044  &      49285 & &      29315 \\
        \hline
    \end{tabular}
\end{table}

\begin{figure}
    \centering
    \includegraphics[trim={0 0.7cm 0 0},clip,width=0.85\linewidth]{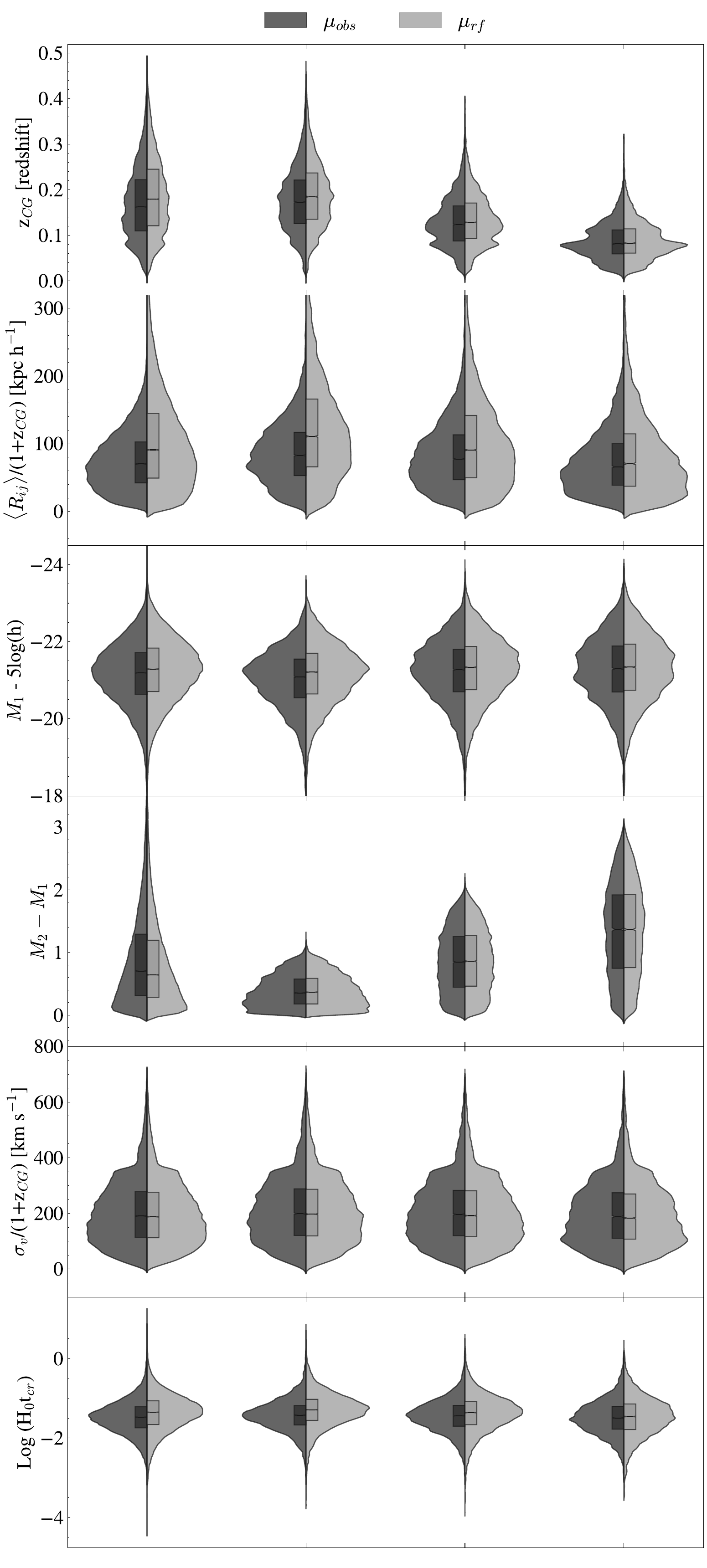}
    \includegraphics[trim={0 0 0 0.1cm},clip,width=0.85\linewidth]{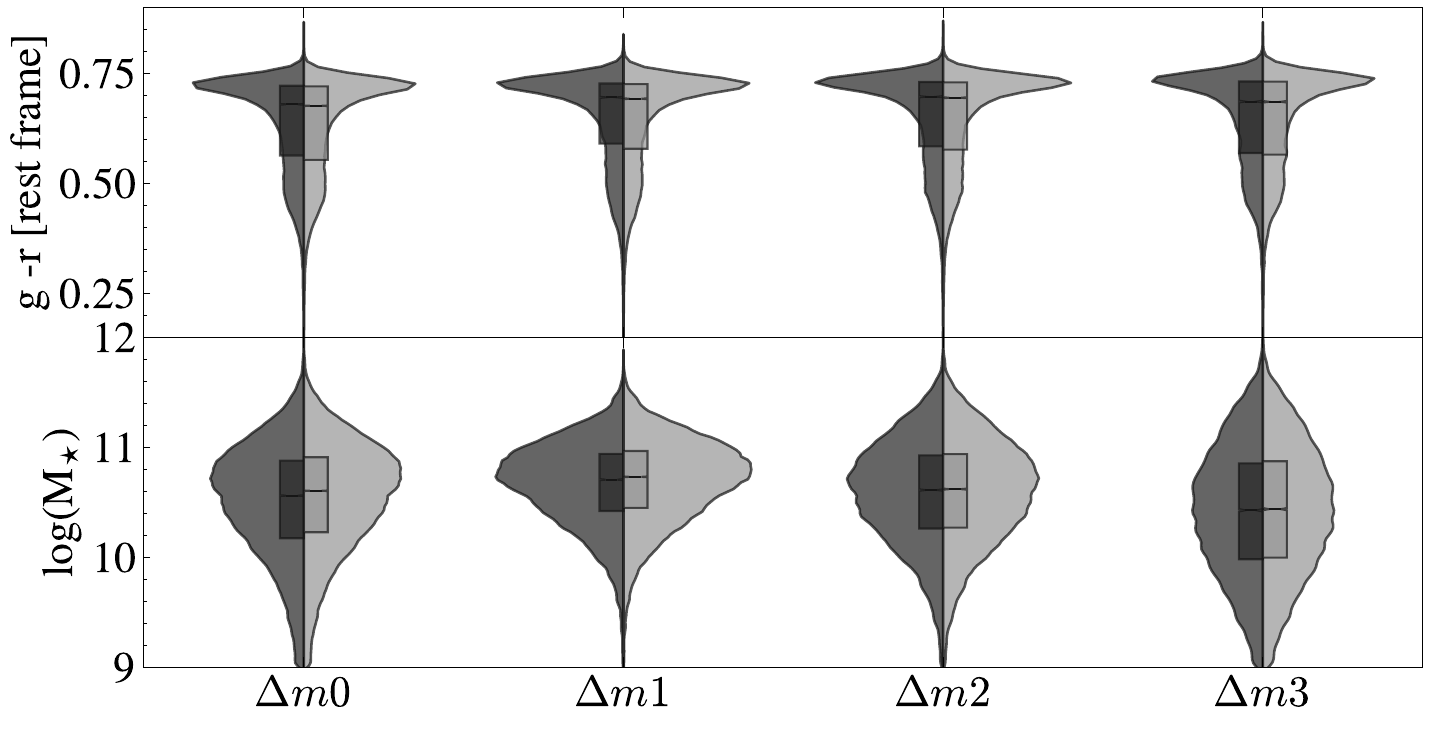}
    \caption{Comparison of CG properties between the samples identified in the mock catalogue using $\mu_{\rm obs}$ (left) and $\mu_{\rm rf}$ (right). Boxplot and violin diagrams are shown to compare several CG properties. From top to bottom: redshift, median projected distance between galaxies, absolute $r$-band magnitude of the brightest galaxy, difference in absolute $r$-band magnitude between the two brightest galaxies, group velocity dispersion, dimensionless crossing time, galaxy colour, and galaxy stellar mass.}
    \label{appfig:01}   
\end{figure}

\begin{table}
\centering
\caption{Medians of the CG properties identified with $\mu_{obs}$ and $\mu_{rf}$ in the full mock catalogue (fullMC), and p-values of the two-sample Kolmogorov--Smirnov test comparing the two distributions. The uncertainties (in brackets) correspond to the 95\% confidence interval of the median.}
\label{tab:ks_pvalues_mu}
\resizebox{\columnwidth}{!}{%
\begin{tabular}{lccccc}
\hline 
 & \multicolumn{5}{c}{$\mu_{obs}$ vs $\mu_{rf}$} \\
\cline{2-6}
 & & $\Delta m0$ & $\Delta m1$ & $\Delta m2$ & $\Delta m3$ \\
 \hline
\multirow{5}{*}{$z_{CG}$} & $\mu_{obs}$ &  $0.163$ & $ 0.173$ &	 $ 0.124$ &	 $ 0.081$ \\
                                    &  &  $(0.001)$ &  $(0.002)$ &	 $(0.001)$ & $(0.001)$ \\
                          & $\mu_{rf}$ &  $ 0.179$ &	 $0.185$ &  $ 0.128$ &	 $ 0.083$ \\
                                   &   &  $(0.001)$ & $(0.001)$ & $(0.001)$ &  $(0.001)$ \\
                          & p-value &  $ <0.0001 $ &	  $<0.0001 $ & $<0.0001$ & $0.08$ \\
\hline
\multirow{5}{*}{$\frac{R_{ij}}{1+z_{CG}}$} & $\mu_{obs}$ & $ 70.4$ & $82.4$ &	$ 77.7$ &  $ 66.0$ \\
                                                         & & $(0.6) $ &	$(1.1) $ &	$(1.1) $ &  $(1.5) $ \\
                                            & $\mu_{rf}$ & $ 91.0$ &	$110.9$ & $ 90.7$ & $70.5$ \\
                                                         & & $(0.7) $ & $(1.3) $ & $(1.3) $ & $(1.6) $ \\
                                               & p-value & $  <0.0001 $ &	$<0.0001$ &	$<0.0001 $ & $<0.0001$ \\
\hline
\multirow{5}{*}{$M_1$} & $\mu_{obs}$ & $ -21.14$ &  $ -21.04$ &  $ -21.22$ &  $ -21.24$ \\
                                   & & $(0.01) $ &  $(0.02) $ & $(0.02) $ &  $(0.03) $ \\
                        & $\mu_{rf}$ & $ -21.25$ & $ -21.18$ & $ -21.33$ & $ -21.34$ \\
                                  & & $(0.01)$   & $(0.01)$ &  $(0.02)$ &  $(0.02)$ \\
                        & p-value & $  <0.0001 $ & $<0.0001 $ &	  $<0.0001$ &	  $<0.0001$ \\
\hline
\multirow{5}{*}{\small $M_2-M_1$} & $\mu_{obs}$ & $0.69$ & $0.35$ & $0.84$ & $1.36$ \\
                                              & & $(0.01)$ & $(0.01)$ & $(0.01)$ & $(0.03)$ \\
                                   & $\mu_{rf}$ &  $0.64$ & $0.36$ & $0.86$ & $ 1.37$ \\
                                              & & $(0.01)$ & $(0.01)$ &  $(0.01)$ & $(0.02)$ \\
                                      & p-value & $<0.0001 $ & $<0.0001$ & $0.11$ & $0.98 $ \\
\hline
\multirow{5}{*}{$\frac{\sigma_v}{1+z_{CG}}$} & $\mu_{obs}$ &  $ 191$ & $199$ & $197$ & $189$ \\
                                                           & & $(2)$ & $(3)$ & $(3)$ & $(4)$ \\
                                                & $\mu_{rf}$ & $188$ & $197$ & $192$ & $184$ \\
                                                           & & $(1)$ & $(2)$ & $(2)$ & $(3)$ \\
                                                 & p-value & $0.12$ & $0.76 $ &  $0.16 $ & $0.48 $ \\
\hline
\multirow{5}{*}{$H_0\ t_{cr}$} & $\mu_{obs}$ &  $-1.47$ & $-1.42$ & $-1.44$ & $-1.49$ \\
                                           & & $(0.01)$ & $(0.01)$ & $(0.01)$ & $(0.01)$ \\
                                & $\mu_{rf}$ &  $-1.35$ & $-1.29$ & $-1.36$ & $-1.46$ \\
                                           & & $(0.01)$ & $(0.01)$ & $(0.01)$ & $(0.01)$ \\
                                  & p-value  & $<0.0001$ & $<0.0001$ & $<0.0001$ & $<0.0001$ \\
\hline
\multirow{5}{*}{$g-r$} & $\mu_{obs}$ &  $0.679$ & $0.696$ & $0.697$ & $0.686$ \\
                                   & & $(0.008)$ & $(0.001)$ & $(0.001)$ & $(0.002)$ \\
                      & $\mu_{rf}$ &  $0.686$ & $0.693$ & $0.695$ & $0.686$ \\
                                   & & $(0.007)$ & $(0.001)$ & $(0.001)$ & $(0.002)$ \\
                         & p-value &  $<0.0001$ & $<0.0001$ & $0.004$ & $0.56$ \\
\hline    
\multirow{5}{*}{$\log(M_{\star})$} & $\mu_{obs}$ &  $10.562$ & $10.707$ & $10.613$ & $10.429$ \\
                                               & & $(0.003)$ & $(0.005)$ & $(0.006)$ & $(0.009)$  \\
                                   & $\mu_{rf}$ &  $10.610$ & $10.733$ & $10.622$ & $10.439$ \\
                                               & & $(0.003)$ & $(0.004)$ & $(0.005)$ & $(0.009)$ \\
                                    & p-value &  $<0.0001$ & $<0.0001$ & $0.09$ & $0.41$ \\
\hline    
\end{tabular}
}
\end{table}

To this end, we ran the CG identification algorithm on the mock catalogue, following the procedure described in Sect.~\ref{sec:CGs}. In both runs, we applied the population, BGG flux limit, velocity concordance, local isolation, and compactness criteria. We computed the group observer-frame surface brightness ($\mu_{\rm obs}$) in one set of runs and the group rest-frame surface brightness ($\mu_{\rm rf}$) in the others to apply the compactness criteria. 
We also excluded CGs too close to the boundary of the catalogue mask, using the same criterion as for the observational sample.
Since galaxies in the mock catalogues are sizeless particles, we assigned them sizes to account for possible blending in observations. We estimated each galaxy half-light radius from its stellar mass using the relations described by \cite{Lange+15} for $z<0.1$ and \cite{mowla+19} for $0.1<z<0.5$. We treated two galaxies as blended if their angular separation was smaller than the angular half-light radius of at least one of them.
In this analysis, blending affects only the inferred group membership. Its effect is particularly important for triplets: if two members are blended, only two distinct sources remain, and the system is excluded from the CG sample.

The numbers of CGs for different $\Delta m$ and varying the surface brightness estimations are shown in Table~\ref{app:tab1} in the columns for the full mock catalogue.
CGs identified using $\mu_{\rm obs}$ represent the 72, 66, 56, and 59\% of those identified using $\mu_{\rm rf}$ for the $\Delta m3$, $\Delta m2$, $\Delta m1$, and $\Delta m0$ samples, respectively. 
We compared the systems from the two identifications in detail by matching their member galaxies and we found that almost all CGs ($\sim 99\%$) identified using $\mu_{\rm obs}$ are also present in the corresponding $\mu_{\rm rf}$ samples. 
Therefore, the differences in the number of systems represent the incompleteness of the $\mu_{\rm obs}$ samples. The increase in this incompleteness as the $\Delta m$ decreases is related to the redshift depth of each sample (see Fig.~\ref{fig:4}) since the observer-frame and the rest-frame surface brightness become more different at larger redshifts.

Figure~\ref{appfig:01} shows the comparison between the distributions of the main properties of CGs in both identifications, while Table~\ref{tab:ks_pvalues_mu} lists the medians of these properties with their 95\% confidence intervals, together with the p-values of two-sample Kolmogorov--Smirnov (KS) tests.
In general, the shape and ranges of the distributions are very similar for the two samples. The main difference is that using $\mu_{\rm rf}$ includes additional systems at higher redshifts. 
The surface brightness correction becomes larger with increasing redshift, allowing systems that failed the compactness criterion based on $\mu_{\rm obs}$ to fall below the threshold when $\mu_{\rm rf}$ is used. 
In addition, identification based on $\mu_{\rm rf}$ yields CGs with larger projected intergalaxy separations and, consequently, larger crossing times. By contrast, the distributions of velocity dispersion, the magnitude gap between the two brightest galaxies, and stellar mass are highly consistent between the two samples. The KS test indicates that the distributions of brightest-galaxy magnitudes differ; however, their median values differ by only about 0.1 mag. A similar pattern is observed for galaxy colours.
Overall, the properties of the two samples remain in very good agreement.

We also compared the properties of the two samples as a function of redshift. Following the procedure described in Sect.~\ref{sec:cg_redshift}, we constructed complete volume-limited samples by applying cuts in absolute magnitude and redshift. 
We observed that the two identifications yield very similar trends in CG properties with redshift. We therefore conclude that both approaches give consistent results for the properties studied. However, using $\mu_{\rm rf}$ produces larger CG samples by including systems that are missed when $\mu_{\rm obs}$ is used.

\begin{figure}
    \centering
    \includegraphics[width=0.59\linewidth]{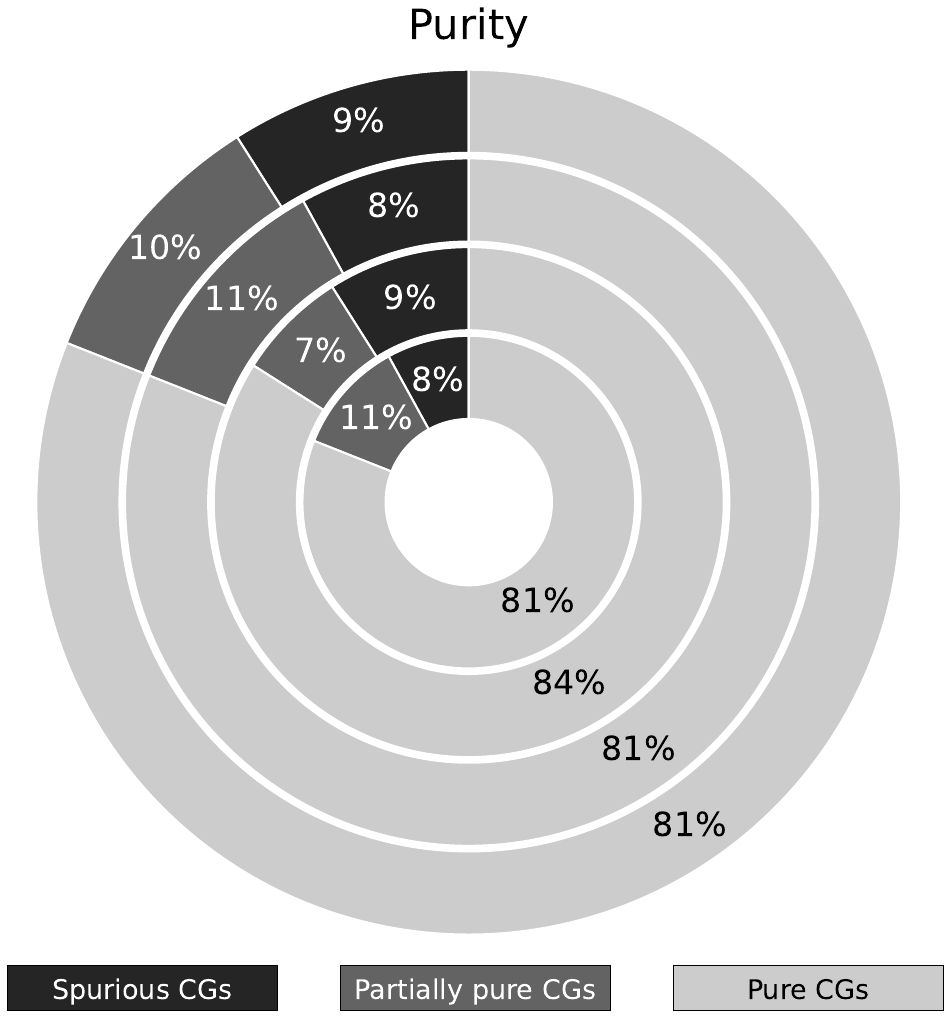}
    \includegraphics[width=0.59\linewidth]{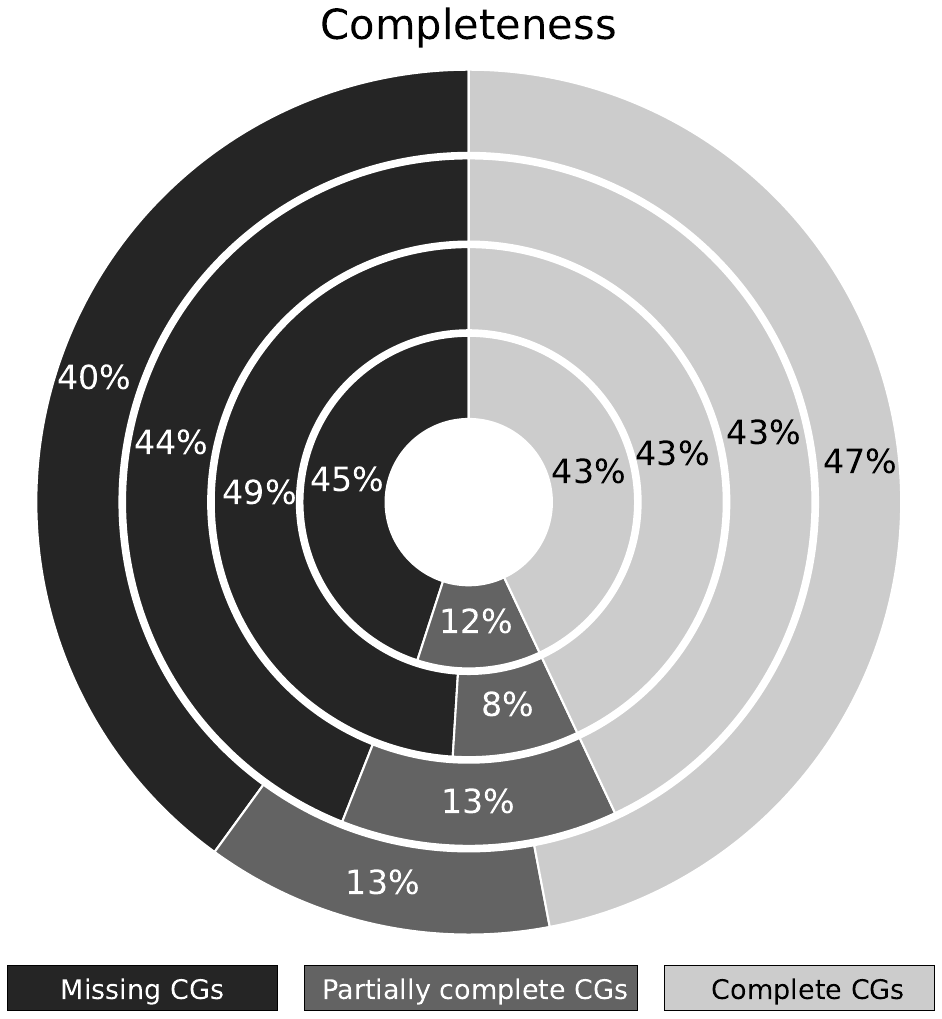}
    \includegraphics[width=\linewidth]{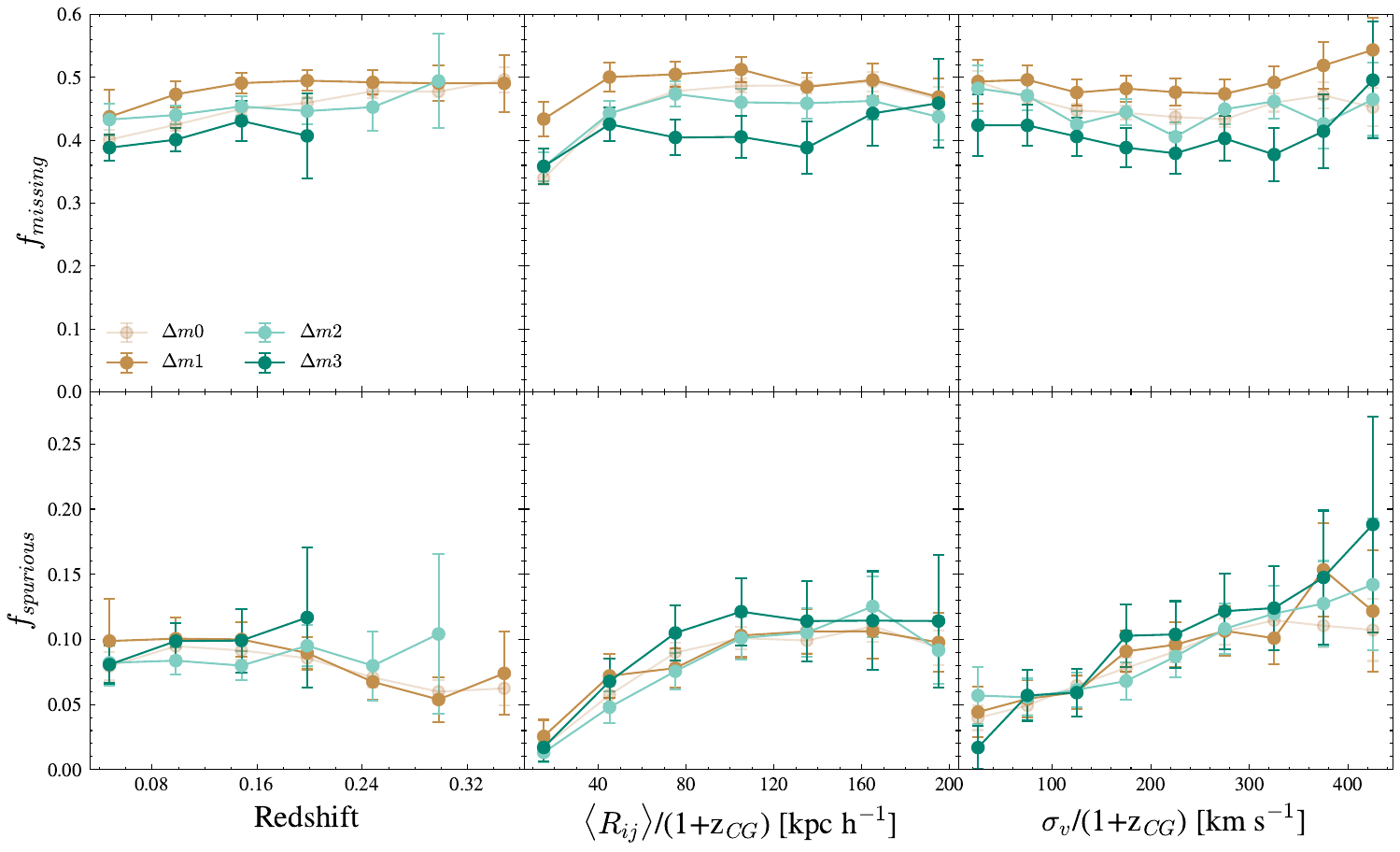}
    \caption{Ring diagrams showing the purity (top) and completeness (middle) of the CG samples, based on a comparison of identifications in the full mock catalogue and in the mock catalogue with incompleteness due to fibre collisions. Each ring is divided into three categories. From the outermost to the innermost ring, the results correspond to the $\Delta m3$, $\Delta m2$, $\Delta m1$, and $\Delta m0$ samples, respectively. Bottom panels display the fraction of missing and spurious CGs as a function of CG properties.}
    \label{appfig:03}   
\end{figure}

\subsection{Testing the effect of the fiber collision in DESI DR1 in the CG identification}
\label{apx:0fib}

The DESI DR1 is affected by several sources of observational incompleteness and systematic uncertainty. These include photometric variations associated with imaging systematics, failures in the determination of reliable redshifts, inhomogeneous spatial coverage caused by partial tile overlap, and fibre-assignment incompleteness arising from competition among targets in the focal plane.

It is important to emphasise that selecting a region with high survey completeness (shown in Fig.~3 of \citealt{desi}) does not ensure that all DR9 photometric sources down to the magnitude limit were observed. This map only represents the fraction of planned tiles that were observed by the telescope. Because of physical and instrumental constraints, including the finite patrol radius of the 5000 robotic positioners, veto regions around bright stars, and target-priority conflicts among nearby sources, the completeness of individual target assignment is always lower than the coverage indicated by the survey-completeness map.

In this work, however, we restricted the analysis to the Bright Galaxy Survey (BGS) sample in regions with survey completeness above 90\%. In these regions, most sources of incompleteness become secondary: the spectroscopic success rate of the BGS is very high (98.9\%), imaging systematics are small, and the spatial tile coverage is nearly uniform. In this high-completeness regime, the dominant remaining observational incompleteness is the loss of close galaxy pairs caused by collisions and competition between robotic fibres. We therefore modelled only this effect; the remaining sources of incompleteness were not included in the mock catalogues.

Fibre-collision incompleteness arises from the mechanical constraints of the DESI focal plane, where each robotic positioner has a finite patrol radius of approximately $1.48'$ ($\approx 90''$). At angular separations smaller than this scale, two adjacent fibres cannot be positioned simultaneously during a single pass \citep{lasker+25}. This produces a strong suppression of observed close pairs, known as the collision window. The suppression becomes severe below $\theta \lesssim 0.02^\circ$ ($\approx 1.2'$), where pair losses range from 60\% to 80\% for some galaxy samples \citep{bianchi+25}. For the BGS sample in DR1, the overall fibre-assignment completeness is 63.6\% across the full first-year footprint. This value increases to 90.5\% in regions with $N_{\text{tile}} \ge 3$ and reaches 95.7\% for $N_{\text{tile}} \ge 4$. Despite these high individual assignment rates, the deficit of pairs at small angular separations ($\theta < 0.02^\circ$) remains the main systematic bias that must be addressed.

To quantify the effect of this incompleteness on CG identification in DESI DR1, we constructed a mock catalogue that includes the loss of galaxy pairs caused by fibre collisions. We started from the full mock catalogue used in the previous section and removed galaxies according to a prescription designed to reproduce this incompleteness. We adopted a limiting angular separation of $\theta = 0.02^\circ$ ($1.2'$) to define the galaxy pairs affected by fibre collisions. This choice is based on the empirical measurements of the collision window presented by \cite{bianchi+25}, who show that the strong suppression of pairs below $\theta \lesssim 0.02^\circ$ cannot be corrected using simple individual-completeness weights. Although the mechanical patrol radius of the fibres extends to $\approx 1.48'$ ($90''$; \citealt{lasker+25}), overlapping passes ($n_{\text{tile}} > 1$) partly reduce the incompleteness at intermediate scales, concentrating the regime of severe pair loss below $0.02^\circ$.

\begin{figure}
    \centering
    \includegraphics[trim={0 0.7cm 0 0},clip,width=0.85\linewidth]{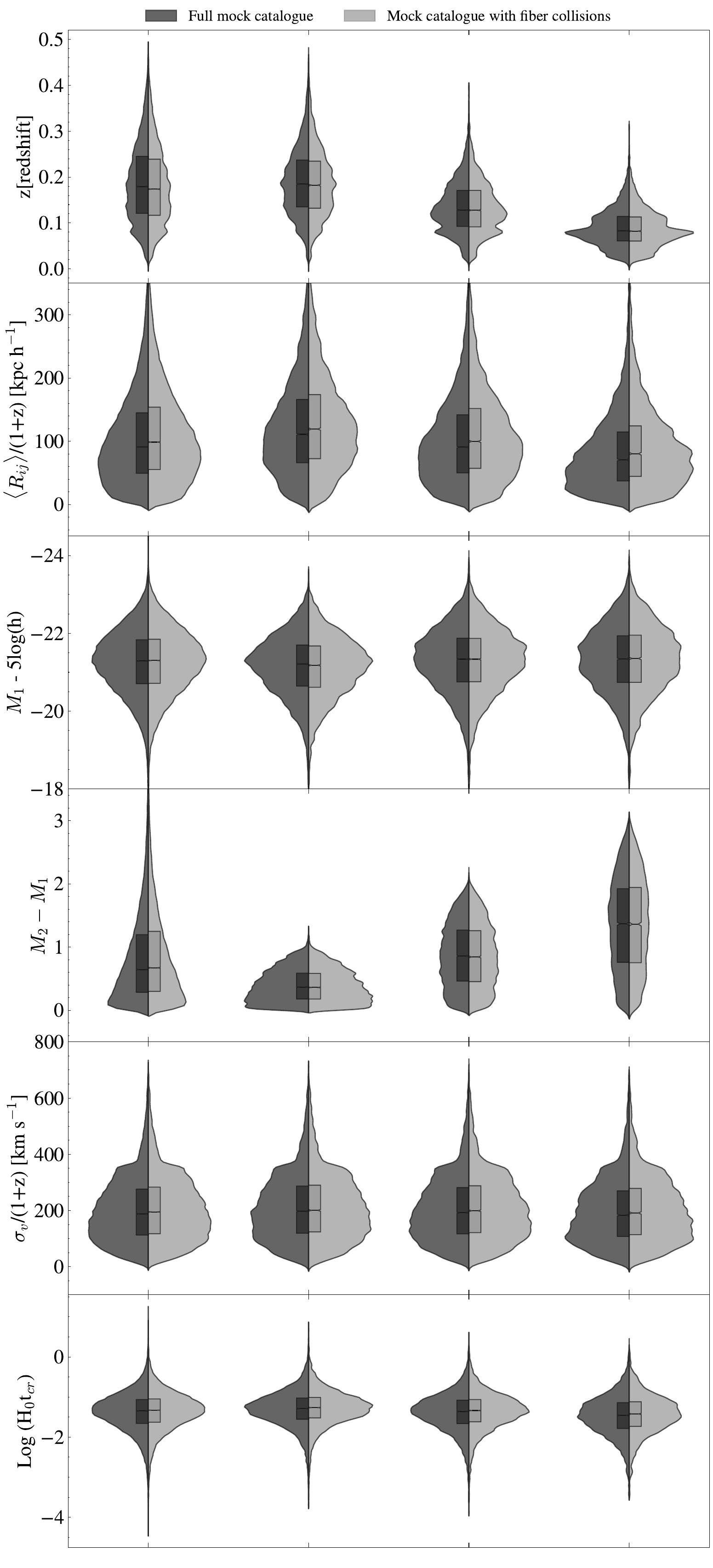}
    \includegraphics[trim={0 0 0 0.1cm},clip,width=0.85\linewidth]{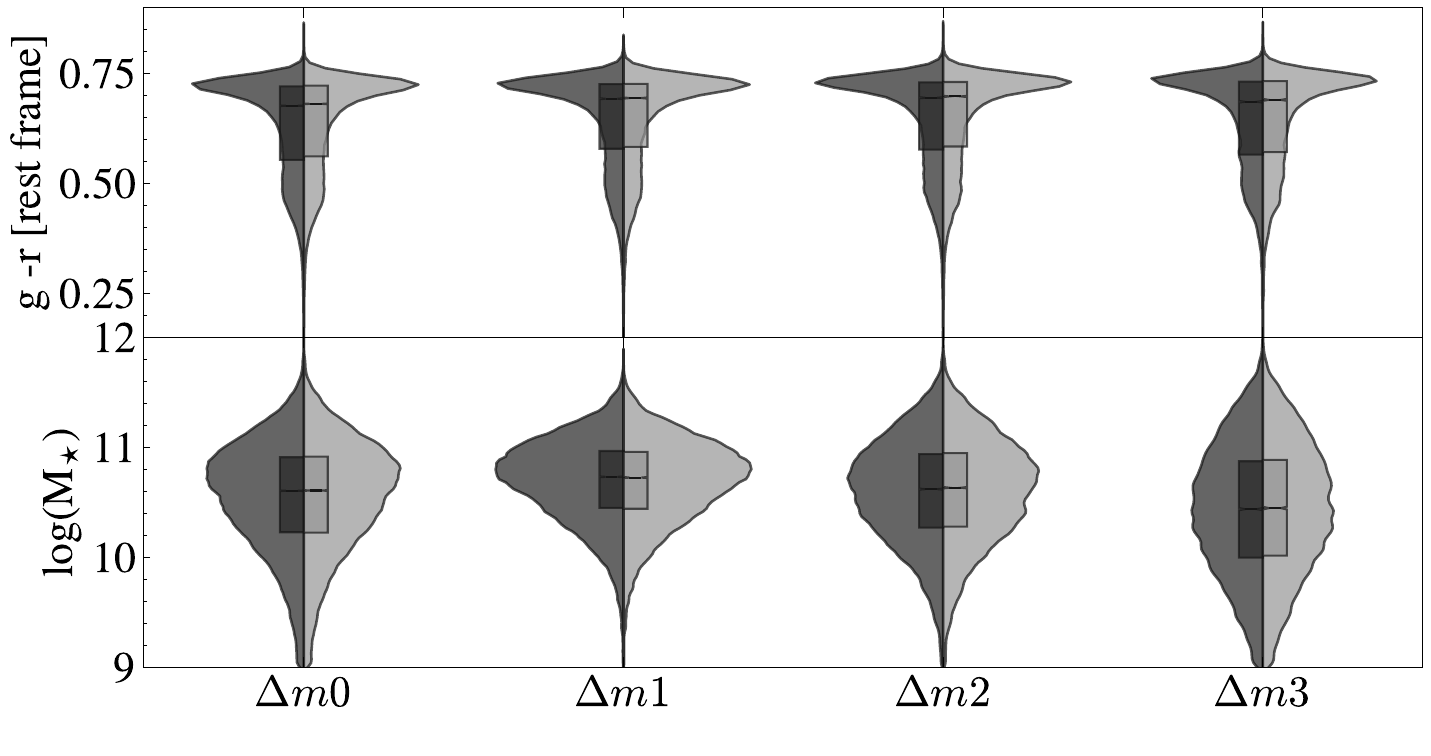}
    \caption{Same as in Fig.~\ref{appfig:01} but for CG identified in the full mock catalogue and in the mock catalogue with fiber collisions. In this case, both identifications are performed using $\mu_{\rm rf}$.}
    \label{appfig:04}   
\end{figure}

The full mock catalogue contains 1\,029\,431 galaxy pairs separated by less than this limit, and the galaxies potentially affected by this incompleteness represent approximately 40\% of the full galaxy sample. This effect is particularly important for DESI because of the depth associated with its magnitude limit of 19.5. For comparison, a catalogue two magnitudes shallower, with a limit of 17.5 and the same solid angle as our DESI sample, would contain 205\,638 galaxies and 18\,873 galaxy pairs separated by less than $0.02^\circ$, affecting approximately 9\% of its galaxies. 
Modelling the loss of these pairs requires an estimate of the probability that a galaxy in a close pair is assigned a fibre. \cite{adame+25lss} report a fibre-assignment completeness for individual BGS targets of 63.6\% over the full DR1 footprint, which increases to 81.5\% in regions covered by at least two tiles ($N_{\rm tile} \ge 2$). 
Since approximately 85\% of the galaxies in our parent sample have $N_{\rm tile} \ge 2$, we adopted an assignment probability of $\sim81\%$ for galaxies in close pairs as our fiducial case. In our scheme, each pair is retained complete with probability $p$; otherwise, one of its members is removed. A galaxy in an isolated pair therefore survives with probability $p + (1 - p)/2$, and an assignment probability of 81\% corresponds to $p = 0.62$. This procedure removed $389\,195$ companion galaxies, corresponding to $\sim38\%$ of the close pairs.
Hereafter, we refer to the mock catalogue with fibre collisions as MCfc and to the complete mock catalogue as fullMC. We apply the CG searching algorithm in both mock catalogues with the four magnitude-gap criteria described in Sect.~\ref{sec:CGs}, producing pairs of samples with or without close galaxy pairs for each identification.
To construct the MCfc, we first identified close galaxy pairs in the fullMC. For each galaxy, we searched for its nearest angular neighbour and defined a pair when their separation was smaller than $\theta = 0.02^\circ$. Pairs with separations smaller than the angular half-light radius of either member were excluded, since these galaxies are treated as blended (Sect.~\ref{apx:0mu}). Because a galaxy can be the nearest neighbour of several galaxies, it may belong to more than one pair, whereas mutual nearest neighbours were counted as a single pair. 
In each of the remaining pairs, one member was removed according to the following rules:
\begin{enumerate}[(i)]
    \item if neither member belongs to another pair, the removed galaxy is chosen at random;
    \item if only one member also belongs to other pairs, the member that belongs to no other pair is removed, and its companion is flagged as a survivor;
    \item if both members belong to other pairs, the decision is made after rules (i) and (ii) have been applied to all pairs: if one of the members has been flagged as a survivor, its companion is removed; otherwise, the removed galaxy is chosen at random.
\end{enumerate}
Rules (ii) and (iii) prevent the removal of galaxies shared by several pairs. Removing such a galaxy would break all of its pairs at once and would raise the fraction of incomplete pairs above the intended value of $1-p$.

\begin{table}
\centering
\caption{Medians of the CG properties in the full mock catalogue (fullMC) and in the mock catalogue with fibre collisions (MCfc), both identified with $\mu_{rf}$, and p-values of the two-sample Kolmogorov--Smirnov test comparing the two distributions. The uncertainties (in brackets) correspond to the 95\% confidence interval of the median.}
\label{tab:ks_pvalues}
\resizebox{\columnwidth}{!}{%
\begin{tabular}{lccccc}
\hline 
 & \multicolumn{5}{c}{fullMC vs MCfc}\\
\cline{2-6}
 & & $\Delta m0$ & $\Delta m1$ & $\Delta m2$ & $\Delta m3$ \\
 \hline
\multirow{5}{*}{$z_{CG}$} & fullMC &  $ 0.179$ &	 $ 0.185 $ &  $ 0.128$ & $0.083$ \\
   &  &  $(0.001)$ &  $(0.001)$ &	 $(0.001)$ & $(0.001)$ \\
& MCfc & $ 0.174$ &	 $ 0.182$ &	 $ 0.128$ &	 $ 0.082$ \\
  &   &  $(0.001)$ &	 $(0.002)$ &  $ (0.001)$ &  $(0.001)$ \\
& p-value &  $  <0.0001 $ &	  $  0.18 $ &	  $  0.96 $ &	  $  0.95 $ \\
\hline
\multirow{5}{*}{$\frac{R_{ij}}{1+z_{CG}}$} & fullMC &  $ 91.0$ &	 $ 110.9$ &	 $ 90.7$ &  $ 70.5$ \\
   & & $(0.7) $ &	  $(1.3) $ & $(1.3) $ &	 $(1.6) $ \\
& MCfc & $ 98.6$ & $119.3$ & $ 99.8$ & $ 80.2 $ \\
  & & $(0.9)$ & $(1.8)$ & $(1.7)$ & $(2.0)$ \\
& p-value & $  <0.0001 $ &	  $  <0.0001 $ &	  $  <0.0001 $ &	  $  <0.0001 $ \\
\hline
\multirow{5}{*}{$M_1$} & fullMC & $ -21.25$ & $ -21.18$ & $ -21.33$ &  $ -21.34$ \\
  & & $(0.01)$ &  $(0.01)$ &  $(0.02)$ &  $(0.02)$ \\
& MCfc & $ -21.27$ &  $ -21.15$ & $ -21.33$ & $ -21.35$ \\
  & & $(0.01)$ & $(0.02)$ &  $(0.02)$ & $(0.03)$ \\
& p-value & $  0.23 $ &	  $  0.13 $ &	  $  1.00 $ &	  $  0.99 $ \\
\hline
\multirow{5}{*}{\small $M_2-M_1$} & fullMC & $0.64$ & $0.36$ & $0.86$ & $1.37$ \\
  & & $(0.01)$ & $(0.01)$ &  $(0.01)$ & $(0.02)$ \\
& MCfc & $0.67$ & $0.36$ & $0.84$ & $1.36$ \\
  & & $(0.01)$ & $(0.01)$ & $(0.01)$ & $(0.03)$ \\
& p-value &  $ <0.0001 $ &	$ 0.94 $ &	$0.46 $ & $0.97 $ \\
\hline
\multirow{5}{*}{$\frac{\sigma_v}{1+z_{CG}}$} & fullMC & $188$ & $197$ & $192$ & $184$ \\
   & & $(1)$ & $(2)$ & $(2)$ & $(3)$ \\
& MCfc & $195$ & $200$ & $199$ & $191$ \\
  & & $(2)$ & $(3)$ & $(3)$ & $(4)$ \\
& p-value &  $<0.0001$ & $0.23$ & $0.01$ & $0.06 $ \\
\hline
\multirow{5}{*}{$H_0\ t_{cr}$} & fullMC & $-1.35$ & $-1.29$ & $-1.36$ & $-1.46$ \\
  & & $(0.01)$ & $(0.01)$ &	$(0.01)$ & $(0.01)$ \\
& MCfc & $-1.33$ & $-1.26$ & $-1.34$ & $-1.42$ \\
  & & $(0.01)$ & $(0.01)$ & $(0.01)$ & $(0.02)$ \\
& p-value & $<0.0001$ & $<0.0001$ & $<0.0001$ & $<0.0001$ \\
\hline
\multirow{5}{*}{$g-r$} & fullMC & $0.686$ & $0.693$ & $0.695$ & $0.686$ \\
  & & $(0.007)$ & $(0.001)$ &	$(0.001)$ & $(0.002)$ \\
& MCfc & $0.681$ & $0.694$ & $0.698$ & $0.690$ \\
  & & $(0.001)$ & $(0.001)$ & $(0.001)$ & $(0.002)$ \\
& p-value & $<0.0001$ & $0.10$ & $0.002$ & $0.03$ \\
\hline    
\multirow{5}{*}{$\log(M_{\star})$} & fullMC & $10.610$ & $10.733$ & $10.623$ & $10.439$ \\
  & & $(0.003)$ & $(0.004)$ &	$(0.005)$ & $(0.009)$ \\
& MCfc & $10.609$ & $10.729$ & $10.630$ & $10.445$ \\
  & & $(0.005)$ & $(0.006)$ & $(0.008)$ & $(0.009)$ \\
& p-value & $0.14$ & $0.17$ & $0.02$ & $0.32$ \\
\hline    
\end{tabular}
}
\end{table}

As a first step, we compared each pair of CG samples on a group-by-group basis to assess how galaxies missed because of fibre collisions affect the identified systems. Following a procedure similar to that used by \cite{Taverna+22}, we assessed the purity and completeness of the CG samples identified in the MCfc by comparing their member galaxies with those of CGs identified in the fullMC. For the purity analysis, we classified the CGs identified in the MCfc as follows:
\begin{itemize}
   \item Pure CGs: all members of a CG identified in the MCfc belong to a CG identified in the fullMC.
   \item Partially pure CGs: one or more, but not all, members of a CG identified in the MCfc belong to a CG identified in the fullMC.
   \item Spurious CGs: none of the members of a CG identified in the MCfc belong to any CG identified in the fullMC.
\end{itemize}
For the completeness analysis, we classified the CGs identified in the fullMC as follows:
\begin{itemize}
   \item Complete CGs: all members of a CG identified in the fullMC belong to a CG identified in the MCfc.
   \item Partially complete CGs: one or more, but not all, members of a CG identified in the fullMC belong to a CG identified in the MCfc.
   \item Missing CGs: none of the members of a CG identified in the fullMC belong to any CG identified in the MCfc.
\end{itemize}
Figure~\ref{appfig:03} shows the results for all four $\Delta m$ samples. The percentages in each purity category are normalised by the total number of CGs identified in the MCfc, whereas those in each completeness category are normalised by the total number of CGs identified in the fullMC.
The figure shows that the results are nearly independent of the $\Delta m$ value used for identification, as the percentages are similar across the samples. The purity analysis indicates that only about 9\% of the CGs identified in the MCfc are spurious, meaning that they cannot be associated with any CG identified in the fullMC. Thus, the remaining 91\% are either pure or partially pure systems. By contrast, the loss of galaxies due to fibre collisions in the parent catalogue has a strong effect on completeness: approximately 45\% of the CGs identified in the fullMC are entirely missing from the MCfc samples. Therefore, under the adopted collision model, only about half of the systems are recovered, either fully or partially.
We also tested whether the purity and completeness of the sample depends on some of the group properties. 
Bottom panels of Fig.~\ref{appfig:03} show the fractions of missing CGs (relative to the fullMC) and of spurious CGs (relative to the MCfc) as functions of redshift, projected separation, and velocity dispersion. The fraction of missing systems is nearly independent of redshift and velocity dispersion, with values of 40--50\% depending on the sample, and is only slightly lower for the most compact systems. The fraction of spurious CGs is nearly constant with redshift ($\sim$5--10\%), but increases with projected separation and velocity dispersion, reaching $\sim$10--15\% for the most extended systems and those with the highest velocity dispersions. Thus, fibre collisions do not preferentially remove CGs in any particular range of these properties, although the spurious systems introduced by the incompleteness tend to be less compact and more spread in the line of sight.

The loss of about half of the systems due to fibre-collision incompleteness raises the question of whether the recovered CG sample is representative of the full sample that would be obtained without this incompleteness. To address this question, we compared the properties of CGs identified in the two catalogues, following an approach similar to that used in the previous section. 
Figure~\ref{appfig:04} compares several properties of CGs identified in the fullMC and the MCfc, while Table~\ref{tab:ks_pvalues} lists the medians of these properties with their 95\% confidence intervals, together with the p-values of two-sample Kolmogorov--Smirnov (KS) tests. The figure shows that the distributions of all properties preserve their ranges and shapes. However, the KS tests reveal statistically significant differences for some properties. In particular, the median projected separation between galaxies, the velocity dispersion and, consequently, the crossing time, and the galaxy colours show p-values that indicate differences between the two distributions in most samples. The redshift and the magnitude gap differ only in the inhomogeneous $\Delta m0$ sample. These differences are likely due to the $\sim$10\% of spurious CGs included in the MCfc samples, which preferentially have large projected separations and high velocity dispersions (bottom panels of Fig.~\ref{appfig:03}). Nevertheless, the shifts in the medians are small: about 8--10\,$h^{-1}$\,kpc in projected separation ($\sim$10\%), 3--7\,km\,s$^{-1}$ in velocity dispersion ($<$4\%), 0.02--0.04\,dex in crossing time, and 0.001--0.004 mags in galaxy colours. Given the large sample sizes, the KS test is sensitive to such small shifts, which do not imply a different population of systems. The CGs identified in the MCfc are therefore representative of those in the fullMC for the properties examined here.

We also compared the properties of the two samples as a function of redshift, using volume-limited samples as in the previous section. 
As with the overall property distributions, the redshift trends are in very good agreement between the two samples. Therefore, these results indicate that, for the properties examined here, the CG sample identified in the MCfc provides a representative description of the full CG sample that would be obtained from a catalogue without fibre-collision incompleteness.

\begin{figure}
    \centering
    \includegraphics[width=\linewidth]{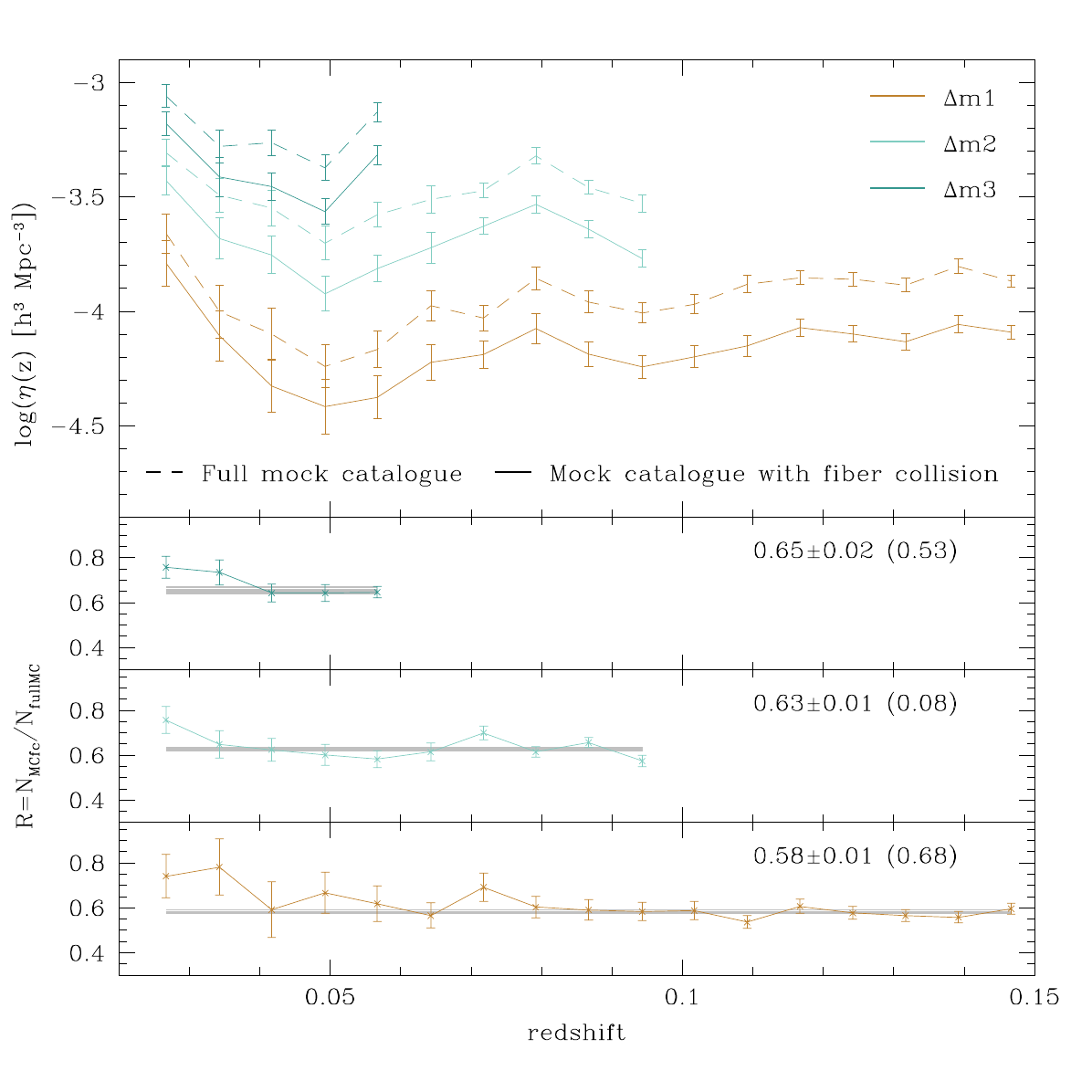}
     \caption{  
        Testing the CG space density as a function of redshift in the mock catalogues.
        Upper panel: CG space density as a function of redshift for the volume limited samples identified in the full mock catalogue (dashed lines) and in the mock catalogue with fibre collisions (solid lines). Lower panels: ratio between the number of CGs identified in the two catalogues for each sample. Error bars are estimated from 1000 bootstrap realizations of sky regions; for $R$, the same regions are resampled in both catalogues. Grey lines show the constant fitted to $R(z)$ excluding the lowest-redshift bin; the fitted values and the p-values of the $\chi^2$ test are quoted in each panel.}
    \label{appfig:06}   
\end{figure}

We also tested how fibre-collision incompleteness affects the CG space density as a function of redshift. For each mock catalogue, we selected volume limited CG samples as in Sect.~\ref{sec:cg_redshift} and computed the differential space density. The uncertainties were estimated by bootstrap resampling of sky regions. We divided the footprint into HEALPix pixels \citep{healpix} with $N_{side}=8$ ($\sim54$ deg$^2$ each) for the $\Delta m2$ and $\Delta m3$ samples, and $N_{side}=16$ ($\sim13$ deg$^2$) for the $\Delta m1$ sample, which has a larger number of redshift bins. The effective area of each pixel was estimated from the fraction of the survey mask contained in it, which accounts for pixels truncated by the mask boundaries. In each of 1000 realizations, we drew the pixels with replacement and recomputed the space density in every redshift bin using the total area of the drawn pixels. Because whole regions of the sky are resampled, these uncertainties include the contributions of spatial clustering and cosmic variance, in addition to Poisson noise.

The upper panel of Fig.~\ref{appfig:06} shows the space densities obtained from the fullMC and the MCfc. The main effect of fibre collisions is an overall reduction of the space density. To quantify whether this reduction depends on redshift, we computed the ratio $R(z) = N_{MCfc}(z)/N_{fullMC}(z)$ in each redshift bin (lower panels). Because the MCfc is derived from the fullMC, the two samples are strongly correlated. We therefore estimated the uncertainties of $R(z)$ using a paired bootstrap: in each realization, the same set of resampled sky regions was used for both catalogues. We then fitted a constant to $R(z)$ using generalised least squares with the full bootstrap covariance matrix, applying the correction of Hartlap et al. (2007) to account for the bias of the inverse covariance estimated from a finite number of regions, and assessed the goodness of fit with a $\chi^2$ test.

The lowest-redshift bin was excluded from these fits. At these redshifts, the fixed angular scale of the fibre-collision window ($0.02^\circ$) corresponds to projected separations of only $\sim30 {\rm \ h^{-1} \ kpc}$. This is much smaller than the typical separations between CG members (Fig.~\ref{fig:4}), so fewer systems are affected and $R(z)$ is higher than in the rest of the range. This bin also contains the smallest number of groups. Over the remaining redshift range, $R(z)$ is consistent with a constant for all samples (see inset labels in lower panels). Linear fits over the same range yield variations of $R$ smaller than 6\% between the extremes of each redshift range, which correspond to less than 0.03 dex in the logarithm of the space density. This is well below the uncertainties of the observed space densities (Fig.~\ref{fig:8}). We therefore conclude that fibre-collision incompleteness reduces the number of identified CGs by a nearly constant factor over the redshift range analysed and does not induce a significant redshift dependence in the CG space density. Consequently, no redshift-dependent correction was applied to the observed space densities.

Finally, we tested the sensitivity of our results to the adopted assignment probability. \cite{adame+25lss} show that the assignment completeness depends almost entirely on $N_{\rm tile}$. From their Table 6, we derived the completeness for each individual value of $N_{\rm tile}$ (48, 76, 89, and 96\% for $N_{\rm tile}$ = 1, 2, 3, and 4, respectively) and weighted these values by the $N_{\rm tile}$ distribution of our parent sample (15, 38, 36, and 10\%, respectively). This yields a mean individual completeness of $\sim75\%$, lower than our fiducial value of 81\%. In addition, galaxies in close pairs compete for fibres and are therefore expected to have assignment probabilities below the sample average. We thus constructed an additional, more pessimistic mock catalogue adopting $p = 0.4$, which corresponds to an assignment probability of 70\% for galaxies in isolated pairs, below the weighted estimate. This value implies the loss of 60\% of the close pairs, consistent with the losses of 60–80\% measured by \cite{bianchi+25} at $\theta < 0.02^\circ$.
Applying this restriction to the full mock catalogue removed 611\,742 galaxies belonging to these pairs. Using this new mock catalogue, we repeated the analysis shown in Fig.~\ref{appfig:03} and found that the resulting sample has a completeness of approximately 25\% and a purity of 80\%. 
Thus, although nearly three quarters of the systems are lost at this higher incompleteness level, the resulting sample retains a high degree of purity. Analyses analogous to those shown in Figs.~\ref{appfig:04} indicate that the properties of this new CG sample remain comparable to those of the full CG sample. 
The only noticeable difference is found in the space-density analysis: the redshift trend remains similar to that shown in Fig.~\ref{appfig:06}, but the density in each bin is lower than that measured from the observations. 
We therefore conclude that, even under this more pessimistic assumption, the trends inferred from the resulting CG sample still reproduce those expected for a complete sample of CGs identified from DESI DR1 without this incompleteness.

\section{Catalogues of compact groups in the DESI survey}
\label{apx:1}
\begin{table}
    \caption{ Galaxy members of compact groups identified in DESI DR1 (example from sample $\Delta m3$).}
    \label{tab:A1}
    \centering
    \resizebox{\columnwidth}{!}{%
    \begin{tabular}{lcccccccc}
        \hline\hline
        CGid & RA & DEC & Redshift & r & g & M$_{r}$- 5log(h) & TARGETID \\
         & [deg] & [deg] &  & [mag] & [mag] &[mag] & \\
        \hline
	    1 & \, 66.263 & -17.560 & 0.142910 & 16.300 & 17.353 & -22.202 &39627369287255905 \\
	    1 & \, 66.266 & -17.575 & 0.143324 & 18.202 & 19.085 & -20.258 &39627369287255972 \\ 
	    1 & \, 66.218 & -17.563 & 0.143109 & 19.036 & 20.052 & -19.456 &39627369287254724 \\
        2 & 341.698 & -10.491 & 0.114825 & 15.809 & 16.786 & -22.153 &39627537965387922 \\
	    2 & 341.686 & -10.498 & 0.114491 & 17.196 & 18.162 & -20.756 &39627537965387697 \\ 
	    2 & 341.701 & -10.529 & 0.114414 & 18.504 & 19.402 & -19.435 &39627537965387976 \\
        3 & 201.096 & \, -9.250 & 0.105060 & 16.194 & 17.132 & -21.551 &39627565425493544\\
	    3 & 201.114 & \, -9.254 & 0.104121 & 18.920 & 19.908 & -18.808 &39627565425493860 \\ 
	    3 & 201.121 & \, -9.243 & 0.104129 & 18.881 & 19.400 & -18.769 &39627565425493978 \\
    \vdots & \vdots & \vdots & \vdots & \vdots & \vdots & \vdots & \vdots\\
        \hline
    \end{tabular}
    }
    \tablefoot{CGid: compact group ID, RA: right ascension (J2000), Dec: declination (J2000), Redshift: CMB redshift, r and g: r-band and g-band observer-frame apparent magnitudes corrected for extinction in the AB system; M$_r$ - 5log(h): rest-frame absolute magnitude in the r band; TARGETID: unique identifier for each object observed by DESI. This table is available at the CDS.}
\end{table}
\begin{table*}
    \caption{Compact groups identified in DESI DR1 (example from sample $\Delta m3$).}
    \label{tab:A2}
    \centering
    \parindent=0pt
    \tabcolsep=2pt
    \begin{tabular}{lcccccccccccc}
        \hline\hline
        CGid & N & RA & DEC & Redshift & {\tiny $\langle R_{ij} \rangle/(1+z_{CG}$) } & $\mu_{\rm rf}$ & {\tiny $\sigma_v/(1+z_{CG})$ }& H$_0$t$_{cr}$ & r$_b$ & M$_1$- 5log(h) & M$_2$- 5log(h) & \texttt{COV\_FLAG} \\
         &  & [deg] & [deg] &  & [kpc h$^{-1}$] & {\tiny [mag arcsec$^{-2}$] } & [km s$^{-1}$] & &[mag] & [mag] &[mag] &  \\
        \hline
        1 & 3 & \, 66.242 & -17.569 & 0.143114 & 285.885 & 26.253 & 78.662 & 0.330 & 16.300 & -22.202& -20.260 & M \\
        2 & 3 & 341.700 & -10.510 & 0.114538 & 183.785 & 25.308 & \, 80.000 & 0.208 & 15.809 & -22.153& -20.757 & L \\
        3 & 3 & 201.108 & \, -9.247 & 0.104125 & \, 91.060 & 25.072 & 184.480 & 0.045 & 16.194 & -21.551 & -18.809 & M  \\
        \vdots & \vdots & \vdots & \vdots & \vdots & \vdots & \vdots & \vdots & \vdots & \vdots & \vdots & \vdots & \vdots \\
        \hline
    \end{tabular}
    \tablefoot{CGid: compact group ID, N: number of galaxy members, RA: group centre right ascension (J2000), Dec: group centre declination (J2000), Redshift: group CMB redshift, $\langle R_{ij} \rangle / (1+z_{ZG})$: median of the projected separations between galaxy members, $\mu_{\rm rf}$: r-band group surface brightness, $\sigma_v/(1+z_{CG})$: radial velocity dispersion, H$_0$t$_{cr}$: dimensionless crossing time, r$_b$: r-band observer-frame apparent magnitude of the brightest galaxy, M$_1$- 5log(h) / M$_2$- 5log(h): r-band rest-frame absolute magnitude of the brightest/second brightest galaxy of the group; \texttt{COV\_FLAG}: coverage indicator for the expected level of membership completeness of the system (L: low, M: medium, H: high). This table is available at the CDS. }
\end{table*}

In this appendix, we present the first catalogues of compact groups derived from the DESI survey. These catalogues encompass four CG samples: $\Delta m3$, $\Delta m2$, $\Delta m1$, and $\Delta m0$ (see Table~\ref{tab:1}).
Table~\ref{tab:A1} shows the properties of the compact group members, and Table~\ref{tab:A2} details the properties of the CGs. Given the similar format of the tables for each sample, we only show an example from the $\Delta m3$ catalogue. 
Table~\ref{tab:A2} includes a column named \texttt{COV\_FLAG}, which is a coverage-based indicator of the expected level of spectroscopic membership completeness of each system. It is defined using the minimum DESI $N_{\rm tile}$ value (the number of overlapping tiles observed with good hardware) among the member galaxies: Low (L) if $\min(N_{\rm tile})=1$, Medium (M) if $\min(N_{\rm tile})=2$, and High (H) if $\min(N_{\rm tile})\geq3$. This flag is only a qualitative proxy for spectroscopic coverage. It is neither a probability nor a calibrated completeness estimate, and it does not account for fibre-assignment competition (e.g. close pairs), redshift failures, or other selection effects. We note that it is a conservative group-level indicator because a single member with $N_{\rm tile}=1$ classifies the entire system as L. The criterion is also relatively strict because the threshold for an H classification, $\min(N_{\rm tile})\geq3$, lies close to the nominal upper limit of $N_{\rm tile}=4$ for the BGS bright programme. 
Using this proxy, we find that 54, 49, 42, and 52\% of the CGs are classified as H, whereas 7, 10, 13, and 8\% fall into the L category for the $\Delta m1$, $\Delta m2$, $\Delta m3$, and $\Delta m0$ samples, respectively. Thus, approximately 50\% of the CGs in each catalogue have a high expected level of membership completeness based on their spectroscopic coverage. 
Future data releases are expected to include additional spectroscopic observations and may therefore recover galaxies currently missing from CG regions. Nevertheless, the inclusion of previously unobserved galaxies within the projected region of a group would not necessarily cause the system to fail the CG selection criteria.

The full version of the complete set of catalogues used in this work will be available through the VizieR catalogue access tool \citep{vizier}.

\section{Statistical test results}
\label{apx:2}
This section presents tables containing the results of the statistical analyses described in Sects.~\ref{sec:galpop} and \ref{sec:cg_redshift}.

Table~\ref{tab:logit} presents the statistical analysis of the fractions of different galaxy populations in CGs as functions of group velocity dispersion and crossing time (see Fig.~\ref{fig:6}). The table gives the difference in fraction between the two extreme bins, as obtained from a binomial logistic regression model. The superscript and subscript values indicate the upper and lower limits of the 95\% confidence interval estimated using bootstrap resampling. The corresponding $p$-value is given in parentheses and was obtained from a likelihood-ratio test (LRT) comparing a model with a free slope with a null model of constant fraction.

Table~\ref{tab:medians} gives the medians of the velocity-dispersion and dimensionless crossing-time distributions, together with their corresponding 95\% confidence intervals, for different CG subsamples defined according to their fractions of different galaxy populations (see Fig.~\ref{fig:7}).

\begin{table}
\caption{Statistical measurements for the CG galaxy populations as a function of CG velocity dispersions and dimensionless crossing time (see Sect.~\ref{sec:galpop}, Fig.~\ref{fig:6}).}
\label{tab:logit}
\centering
\resizebox{\columnwidth}{!}{%
\begin{tabular}{ccrrr}
\hline\hline
 & Property                                         & $\Delta m1$ & $\Delta m2$ & $\Delta m3$ \\
\hline
\multirow{8}{*}{\begin{sideways}$\sigma_v/(1+z_{CG})$\end{sideways}} & $f_q$ & $0.23\substack{0.25\\0.20}$ & $0.22\substack{0.24\\0.20}$ & $0.27\substack{0.30\\0.24}$ \\
    &  & (<0.0001) & (<0.0001) & (<0.0001) \\
 & $f_{red}$ & $0.19\substack{0.21\\0.16}$ & $0.21\substack{0.24\\0.19}$ & $0.28\substack{0.31\\0.25}$ \\
    &  & (<0.0001) & (<0.0001) & (<0.0001) \\
 & $f_{old}$ & $0.22\substack{0.25\\0.20}$ & $0.24\substack{0.26\\0.21}$ & $0.27\substack{0.30\\0.24}$ \\
    &  & (<0.0001) & (<0.0001) & (<0.0001) \\
 & $f_{early}$ & $0.18\substack{0.21\\0.16}$ & $0.18\substack{0.21\\0.16}$ & $0.21\substack{0.25\\0.18}$ \\
    &  & (<0.0001) & (<0.0001) & (<0.0001) \\
\hline
\multirow{8}{*}{\begin{sideways}$H_0\ t_{cr}$\end{sideways}} & $f_q$ & $0.03\substack{0.06\\0.01}$ & $-0.01\substack{0.02\\-0.04}$ & $-0.12\substack{-0.08\\-0.15}$ \\
    &  & (0.03) & (0.41) & (<0.0001) \\
 & $f_{red}$ & $-0.04\substack{-0.01\\-0.06}$ & $-0.06\substack{-0.04\\-0.09}$ & $-0.14\substack{-0.10\\-0.17}$ \\
    &  & (0.03) & (<0.0001) & (<0.0001) \\
 & $f_{old}$ & $0.05\substack{0.08\\0.02}$ & $-0.01\substack{0.03\\-0.03}$ & $-0.08\substack{-0.05\\-0.12}$ \\
    &  & (0.003) & (0.89) & (<0.0001) \\
 & $f_{early}$ & $0.12\substack{0.16\\0.09}$ & $0.04\substack{0.07\\0.01}$ & $-0.04\substack{-0.01\\-0.08}$ \\
    &  & (<0.0001) & (0.01) & (0.03) \\
\hline
\end{tabular}
}
\tablefoot{The first row gives $\Delta f$ between the lowest and highest bins of the property at left; superscripts and subscripts give the 95\% confidence limits. The second row gives the LRT $p$-value comparing a free-slope model with a constant-fraction model. Galaxies are treated as independent, neglecting within-group correlations.}
\end{table}

Table~\ref{tab:denz} presents the results of the statistical analysis of the CG space density as a function of redshift (see Fig.~\ref{fig:8}). The table gives the parameters of the linear fit to the logarithm of the space density, obtained using a Poisson GLM with a log link and the survey volume in each bin as an offset. It also gives the $p$-value obtained from the LRT and the difference in the logarithm of the CG space density between the extremes of the redshift range. The superscript and subscript values indicate the upper and lower limits of the corresponding 95\% confidence interval, respectively.

Finally, Table~\ref{tab:spearman} presents the results of the statistical analyses of the evolution of CG properties with redshift (see Fig.~\ref{fig:9}). For the fractions of quenched and red galaxies, the results were obtained using an analysis similar to that described for Table~\ref{tab:logit}, but with redshift as the independent variable. For the remaining properties, the table gives the Spearman rank correlation coefficients and their corresponding p-values.

\begin{table}
\caption{Medians of the velocity dispersions and dimensionless crossing times distribution and its associated 95\% confidence interval for different subsamples of CGs. The subsamples are defined according to the fraction of quenched, red, old and early galaxies for each CG: $F_0$ ($0\le f_i<0.25$), $F_{33}$ ($0.25\le f_i<0.50$), $F_{66}$ ($0.50\le f_i<0.75$) and $F_{100}$ ($0.75\le f_i\le 1.00$) with $i$ indicating $q$, $red$, $old$ or $early$ (see Sect.~\ref{sec:galpop}, Fig.~\ref{fig:7})}
\label{tab:medians}
\centering
\resizebox{\columnwidth}{!}{%
\begin{tabular}{cccccccc}
\hline\hline
  &  & \multicolumn{3}{c}{$\sigma_v/(1+z_{CG})$} & \multicolumn{3}{c}{$\log(H_0\ t_{cr})$} \\
\hline
  &  & $\Delta m1$ & $\Delta m2$ & $\Delta m3$ & $\Delta m1$ & $\Delta m2$ & $\Delta m3$ \\
\hline
\multirow{8}{*}{\begin{sideways}Quenched\end{sideways}} & $F_{100}$ & $210$ & $208$ & $204$ & $-1.12$ & $-1.18$ & $-1.28$ \\
                                                        &           & ($\pm 5$) & ($\pm 4$) & ($\pm 6$) & ($\pm 0.01$) & ($\pm 0.01$) & ($\pm 0.02$) \\
  & $F_{66}$ & $190$ & $188$ & $179$ & $-1.14$ & $-1.18$ & $-1.23$ \\
  &          & ($\pm 6$) & ($\pm 6$) & ($\pm 7$) & ($\pm 0.02$) & ($\pm 0.02$) & ($\pm 0.02$) \\
  & $F_{33}$ & $162$ & $157$ & $151$ & $-1.14$ & $-1.17$ & $-1.19$ \\
  &          & ($\pm 8$) & ($\pm 7$) & ($\pm 8$) & ($\pm 0.02$) & ($\pm 0.02$) & ($\pm 0.03$) \\
  & $F_{0}$  & $130$ & $117$ & $98$ & $-1.23$ & $-1.23$ & $-1.21$ \\
  &          & ($\pm 12$) & ($\pm 9$) & ($\pm 10$) & ($\pm 0.05$) & ($\pm 0.05$) & ($\pm 0.06$) \\
\hline
\multirow{8}{*}{\begin{sideways}Red\end{sideways}} & $F_{100}$ & $207$ & $208$ & $203$ & $-1.15$ & $-1.19$ & $-1.29$ \\
                                                        &           & ($\pm 5$) & ($\pm 5$) & ($\pm 6$) & ($\pm 0.01$) & ($\pm 0.01$) & ($\pm 0.02$) \\
  & $F_{66}$ & $193$ & $185$ & $179$ & $-1.12$ & $-1.16$ & $-1.22$ \\
  &          & ($\pm 6$) & ($\pm 5$) & ($\pm 7$) & ($\pm 0.02$) & ($\pm 0.02$) & ($\pm 0.02$) \\
  & $F_{33}$ & $167$ & $153$ & $143$ & $-1.13$ & $-1.17$ & $-1.17$ \\
  &          & ($\pm 8$) & ($\pm 7$) & ($\pm 8$) & ($\pm 0.02$) & ($\pm 0.02$) & ($\pm 0.03$) \\
  & $F_{0}$  & $128$ & $120$ & $106$ & $-1.14$ & $-1.18$ & $-1.21$ \\
  &          & ($\pm 12$) & ($\pm 9$) & ($\pm 11$) & ($\pm 0.05$) & ($\pm 0.05$) & ($\pm 0.05$) \\
\hline
\multirow{8}{*}{\begin{sideways}Old\end{sideways}} & $F_{100}$ & $208$ & $209$ & $203$ & $-1.12$ & $-1.17$ & $-1.27$ \\
                                                        &           & ($\pm 5$) & ($\pm 5$) & ($\pm 7$) & ($\pm 0.01$) & ($\pm 0.01$) & ($\pm 0.02$) \\
  & $F_{66}$ & $196$ & $190$ & $181$ & $-1.13$ & $-1.17$ & $-1.23$ \\
  &          & ($\pm 6$) & ($\pm 5$) & ($\pm 7$) & ($\pm 0.02$) & ($\pm 0.02$) & ($\pm 0.02$) \\
  & $F_{33}$ & $161$ & $160$ & $153$ & $-1.15$ & $-1.19$ & $-1.22$ \\
  &          & ($\pm 8$) & ($\pm 6$) & ($\pm 8$) & ($\pm 0.02$) & ($\pm 0.02$) & ($\pm 0.03$) \\
  & $F_{0}$  & $122$ & $119$ & $103$ & $-1.20$ & $-1.23$ & $-1.21$ \\
  &          & ($\pm 11$) & ($\pm 8$) & ($\pm 10$) & ($\pm 0.05$) & ($\pm 0.05$) & ($\pm 0.05$) \\
\hline
\multirow{8}{*}{\begin{sideways}Early\end{sideways}} & $F_{100}$ & $211$ & $213$ & $206$ & $-1.09$ & $-1.17$ & $-1.25$ \\
                                                        &           & ($\pm 6$) & ($\pm 6$) & ($\pm 9$) & ($\pm 0.02$) & ($\pm 0.02$) & ($\pm 0.03$) \\
  & $F_{66}$ & $193$ & $191$ & $185$ & $-1.13$ & $-1.17$ & $-1.24$ \\
  &          & ($\pm 6$) & ($\pm 5$) & ($\pm 7$) & ($\pm 0.02$) & ($\pm 0.01$) & ($\pm 0.02$) \\
  & $F_{33}$ & $171$ & $165$ & $165$ & $-1.19$ & $-1.19$ & $-1.23$ \\
  &          & ($\pm 7$) & ($\pm 6$) & ($\pm 7$) & ($\pm 0.02$) & ($\pm 0.02$) & ($\pm 0.02$) \\
  & $F_{0}$  & $145$ & $136$ & $116$ & $-1.25$ & $-1.29$ & $-1.22$ \\
  &          & ($\pm 11$) & ($\pm 10$) & ($\pm 10$) & ($\pm 0.04$) & ($\pm 0.04$) & ($\pm 0.05$) \\
\hline
\end{tabular}
}
\tablefoot{The 95\% confidence intervals are shown in parentheses in the second row for each fraction category.}
\end{table}

\begin{table}
\caption{Statistical measurements for the CG density as a function of redshift, for the volume-limited samples (see Sect.~\ref{sec:cg_redshift}, Fig.~\ref{fig:8}).}
\label{tab:denz}
\centering
\tabcolsep=2pt
\begin{tabular}{lccccccccc}
\hline\hline
        && \multicolumn{4}{c}{GLM} && \multicolumn{2}{c}{GLS}\\
        && \multicolumn{4}{c}{Poisson fit} && \multicolumn{2}{c}{Covariance Matrix}\\
\cline{3-6}\cline{8-9}
              && $a$ & $b$ & $p$-value & $\Delta \log(\eta)$ && $c$ & $p$-value \\
\cline{3-6}\cline{8-9}
$\Delta m1$   && 0.28 & -4.34 & 0.5 & $0.03\substack{0.13\\-0.06}$ && $-4.30\pm0.02$ & 0.08\\
$\Delta m2$   && 1.09 & -3.86 & 0.1 & $0.07\substack{0.16\\-0.01}$ && $-3.79\pm0.02$ & 0.20 \\
$\Delta m3$   && 0.14 & -3.55 & 0.9 & $0.001\substack{0.12\\-0.11}$ && $-3.54\pm0.03$ & 0.70 \\
\hline
\end{tabular}
\tablefoot{GLM: $a$ and $b$ are the slope and intercept, respectively, of the linear fit to the logarithm of the CG space density obtained using a Poisson GLM with a log link and an offset. The $p$-value was obtained from the LRT, while $\Delta \log(\eta)$ is the difference in the logarithm of the CG space density between the extremes of the redshift range. The superscript and subscript values indicate the upper and lower limits of the corresponding 95\% confidence interval, respectively. GLS: $c$ is a fitted constant to space density by generalised least squares, using the full covariance matrix between redshift bins obtained from the bootstrap resampling of sky regions, while $p$-values correspond to a $\chi^2$ test to reject constant behaviour.}
\end{table}

\begin{table}
\caption{Statistical measurements for the CG properties as a function of redshift, for the volume-limited samples (see Sect.~\ref{sec:cg_redshift}, Fig.~\ref{fig:9}).}
\label{tab:spearman}
\centering
\tabcolsep=3pt
\begin{tabular}{crrrc}
\hline\hline
Property                                         & $\Delta m1$ & $\Delta m2$ & $\Delta m3$ & $\Delta m0$ \\
\hline
$f_q$ & $-0.14\substack{-0.09\\-0.18}$ & $-0.06\substack{-0.01\\-0.11}$ & $-0.09\substack{-0.03\\-0.15}$ & $0.25\substack{0.26\\0.23}$ \\
      & (<0.0001) & (0.01) & (0.008) & (< 0.0001) \\
$f_{red}$ & $-0.05\substack{0.00\\-0.10}$ & $-0.08\substack{-0.03\\-0.12}$ & $-0.08\substack{-0.02\\-0.14}$ & $0.27\substack{0.28\\0.25}$ \\
      & (0.04) & (0.002) & (0.02) & (< 0.0001) \\
\hline
$M_1-5\log(\rm h)$              & $-0.042$  &  $-0.044$   & $-0.017$   & $-0.314$ \\
                                & (0.12)    & (0.12)      & (0.68)     & ($\ll 10^{-50}$)\\
$\sigma_v/(1+z)$                & $0.002$   &  $0.038$    & $0.026$    & $0.127$ \\
                                & (0.95)    & (0.16)      & (0.54)     & ($\ll 10^{-50}$) \\
$\langle R_{ij} \rangle /(1+z)$ & $0.016$   &  $0.023$    & $0.058$    & $0.393$   \\
                                & (0.56)    & (0.41)      & (0.17)     & ($\ll 10^{-50}$) \\
M2-M1                           & $-0.020$  & $-0.006$    & $0.011$    & $-0.352$ \\
                                & (0.47)    & (0.82)      & (0.80)     & ($\ll 10^{-50}$) \\
$\mu$                           & $-0.006$   & $0.002$     & $0.019$    & $0.130$ \\
                                & (0.81)    & (0.95)      & (0.65)     & ($\ll 10^{-50}$) \\
$H_0 \, t_c$                    & $0.007$   & $-0.026$    & $0.001$    & $0.169$ \\
                                & (0.81)    & (0.35)      & (0.98)     & ($\ll 10^{-50}$) \\
\hline
\end{tabular}
\tablefoot{For $f_q$ and $f_{red}$, the first row gives the difference in fraction obtained from a binomial logistic regression model, $\Delta f$, between the highest- and lowest-redshift bins. The superscript and subscript values indicate the upper and lower limits of the 95\% confidence interval, respectively, and the second row gives the corresponding $p$-value. For the remaining CG properties, the first row gives the Spearman rank correlation coefficient, $r_s$, and the second row gives its two-sided $p$-value. For the $\Delta m1$, $\Delta m2$, and $\Delta m3$ samples, $r_s$ is consistent with zero at the $p\ge0.1$ level.}
\end{table}

\end{document}